\documentclass[11pt,a4paper]{article}

\usepackage[utf8]{inputenc}
\usepackage[T1]{fontenc}
\usepackage{lmodern}
\usepackage[margin=2.5cm]{geometry}
\usepackage{amsmath,amssymb}
\usepackage{graphicx}
\usepackage{xcolor}
\usepackage{xspace}
\usepackage{cite}
\usepackage[hidelinks]{hyperref}

\makeatletter
\DeclareRobustCommand\onedot{\futurelet\@let@token\@onedot}
\def\@onedot{\ifx\@let@token.\else.\null\fi\xspace}
\def\eg{\emph{e.g}\onedot}

\makeatother

\title{Quantum Reconstruction as Regressive Analysis. A Phenomenological Framework for Interpreting Quantum Practice}

\author{%
Harald A. Wiltsche\thanks{Division of Philosophy and Applied Ethics, Link\"oping University, 581 83 Link\"oping, Sweden. Corresponding author: \href{mailto:harald.wiltsche@liu.se}{harald.wiltsche@liu.se}}
\and
Philip Goyal\thanks{Department of Physics, University at Albany, NY 12204, USA}
}

\date{}

\begin{document}

\maketitle

% ---- Accepted-manuscript notice (unnumbered first-page footnote) ----
% TODO: replace the DOI placeholder once the article is published.
\begingroup
\renewcommand\thefootnote{}\footnotetext{Authors' accepted manuscript. Accepted for publication in \emph{Philosophical Transactions of the Royal Society A}. The version of record will be available at \url{https://doi.org/10.1098/rsta.XXXX.XXXX}.}
\addtocounter{footnote}{-1}
\endgroup

\begin{abstract}
Standard interpretations of quantum theory take the textbook formalism as a fixed point and attempt to extract metaphysical intelligibility from selected parts of it. We argue that this strategy---the \emph{interpretation game}---is structurally biased: its characteristic difficulties arise not from insufficient ingenuity but from commitments built into its shared starting point. Progress on these difficulties calls for an alternative methodology, not a better move within the existing one. The alternative we develop draws on two traditions whose affinity has been noted but never developed into a methodology: the quantum reconstruction program and Husserlian phenomenology. Reconstruction inverts the interpretation game's direction, deriving the formalism from operationally grounded principles rather than projecting metaphysical meaning onto it. Phenomenology makes explicit what reconstruction already does implicitly---bracketing metaphysical overreach, returning to physical practice, and exposing how formal structures acquire meaning through that practice. We diagnose the interpretation game in terms of two structural biases---availability bias and normative preselection---develop an alternative built around the regressive orientation, the interpretation-free zone, and the Husserlian epoch\'e, and apply the resulting framework to the interpretive impasse surrounding identical particles, where it shows the deadlock to rest on sedimented conceptual commitments that a reconstructive analysis is able to displace.
\end{abstract}

\noindent\textbf{Keywords:} phenomenology, reconstruction, foundations of quantum mechanics

\section{Understanding quantum theory—the interpretation game}
\label{sec:interpretation-game}
%%%% Insert A head here

More than a century after its formulation, quantum theory remains empirically unmatched, and is arguably the most successful theory ever devised. At the same time, the theory is conceptually contested---its foundational concepts resist stable interpretation, and there is no consensus on what the theory fundamentally describes. What is in question is thus whether the sustained foundational effort to make sense of it, ongoing since the theory's earliest days, has made genuine progress---and if not, why not. 

The question is not merely academic. A stable interpretation of quantum theory would matter for at least three distinct reasons. First, there is a broad cultural interest:~quantum theory mediates our most fundamental interface with physical reality, yet meaningful engagement with what it says about the world remains confined to a narrow specialist community. A functioning interpretation would open that interface to wider intellectual and public culture.  Second, the internal development of physics itself testifies to the potential of interpretational work:~Bell's exploration of entanglement is the canonical example of an investigation that seemed `merely' foundational until it restructured the entire practice of quantum mechanics, generating new experimental programs, new theoretical distinctions, and prompted a wholesale reassessment of what the theory permits and forbids. The lesson is that taking foundational questions seriously can be transformatively productive, not merely clarificatory. Third, the rapid growth of quantum technologies makes the need for genuine understanding increasingly pressing. As quantum technologies move from laboratory to infrastructure, the gap between instrumental mastery and interpretational understanding begins to carry practical, institutional, and even legislative weight.  Quantum cryptography is an instructive case: the security guarantees it offers rest on specific features of quantum theory---the no-cloning theorem, the disturbance introduced by measurement---whose legal and political implications depend on how those features are understood. A stable interpretation of quantum theory would provide a coherent, non-mathematical understanding of such features that is widely accessible. %Whether a quantum-encrypted communication is unconditionally secure in a sense that could withstand legal scrutiny, or whether that security is conditional on interpretational assumptions that remain contested, is not a question that can be deferred indefinitely.

The difficulty with the current situation in foundations of quantum mechanics is not that existing proposals lack sophistication. The problem is rather that the enterprise as a whole lacks a shared and explicit methodology for how the analysis should be carried out and for what would count as a satisfactory outcome. Regarding the outcome, classical mechanics offers a useful benchmark---not as a model to be imitated, but as an existence proof of theoretical coherence. More precisely, what is instructive about classical mechanics is not its specific content but the mutual reinforcement among its three constitutive dimensions:~its metaphysical underpinnings---the picture of nature as composed of persistent, spatiotemporally individuated particles interacting through determinate forces, with atomism and the reality of continuous trajectories as background commitments---were not add-ons to the theory but played a crucial part in giving it its characteristic shape. Its formalism---the Newtonian equations of motion, the Lagrangian and Hamiltonian reformulations---expressed and articulated those commitments in mathematically precise terms.  And its operational-experimental practice---the measurement of positions, momenta, and forces through instruments whose functioning presupposed the very ontology the theory described---closed the circle, giving the metaphysical picture empirical grip. Formalism, ontology, and experimental practice were not three independent achievements subsequently reconciled; they were constitutively interlocked.\footnote{\label{fn:classical-benchmark}The claim that classical mechanics achieved a durable integration of formalism, ontology, and explanatory ideals is itself a retrospective idealization, and a contested one. Already before the emergence of relativity theory, thinkers such as Mach \cite{machScienceMechanicsCritical2013} and Duhem \cite{duhemAimStructurePhysical1991} challenged, from different directions, the idea that classical physics rested on secure ontological foundations rather than convenient fictions or economical descriptions. In the context of contemporary philosophy of science, thinkers such as Nancy Cartwright have argued that even classical physics achieves predictive success not through a unified ontological picture but through a patchwork of idealized models with limited and context-dependent scope \cite{cartwrightHowLawsPhysics1983}. These challenges bear on the realist credentials of classical ontology---whether it correctly describes a mind-independent reality---rather than on the narrower claim at issue here: that, as a matter of practice, classical mechanics' formalism, ontology, and experimental procedures were developed answerably to one another. A related qualification is more directly to our purpose. To speak of \emph{the} metaphysics of classical physics is already to compress a history in which what that metaphysics amounted to was persistently disputed---by the mechanical philosophers and their energeticist opponents, by Mach and Hertz and Duhem, and in the competing construals of Newtonian mechanics developed within
the Kantian tradition. No settled consensus was reached before the framework was superseded. What we invoke as a benchmark is accordingly not the alignment of a canonical classical metaphysics with formalism and practice, but the more modest fact that a working alignment among the three was achieved and sustained, whatever its ultimate interpretation. This qualification matters beyond historical accuracy: as we note below, the classical picture against which quantum theory has been found wanting owes some of its apparent solidity to precisely this retrospective compression.}

Quantum theory presents a strikingly different situation. No comparable coherence among its three constitutive dimensions has been achieved---and, as we discuss in more detail below, specific manifestations of this incoherence, which we call \emph{cross-sphere tensions}, continue to obstruct progress across a wide range of current interpretive proposals. The response to this situation has been broadly uniform:~contemporary interpretations take the textbook formalism as a fixed point and attempt to extract metaphysical intelligibility from selected parts of it. The formalism is taken as a given; the interpretive task is to render it intelligible from outside. We call this the \textit{interpretation game}.\footnote{We use the phrase \textit{interpretation game} in a deliberately neutral sense: not to trivialize interpretive work, but to name a familiar dialectical format in which one takes (some portion of) the textbook formalism as fixed and proposes an ontological, semantic, or normative account that renders it intelligible. Like Turing's "imitation game," the point is not playfulness but the fact that a relatively stable set of moves, constraints, and evaluative expectations governs what counts as an admissible proposal. It is not obvious, however, which portion that is. Wallace has argued that several components of what foundational discussions call orthodox quantum mechanics---among them the projection postulate---play no part in the theory's practical application, so that what interpreters take as their fixed point is in some measure an artifact of the interpretive tradition rather than the theory physicists use \cite{wallaceWhatOrthodoxQuantum2019}. The observation is
consonant with the diagnosis we develop here, though Wallace draws no
obvious methodological conclusion from it.} As we shall discuss further below, ``interpretation game'' labels not the set of all interpretations, but rather a \emph{methodological pattern} which different interpretational \emph{approaches} instantiate to different degrees. Our contention in this paper is not that the existing proposals within this game are insufficiently sophisticated, but that the rules of the game are the source of the difficulty, and that addressing it therefore requires a different starting point rather than a further proposal of the same kind.

The obvious rejoinder is that the interpretation game, whatever its limitations, is the only game in town: the formalism is what we have, so where else could we start? But the history of physics offers a pointed counter-example. Before Einstein, the simultaneity of distant events was treated as a matter of fact about the world, requiring no further analysis---as directly given as the coincidence of two events at the same place. Poincar\'e's analysis showed that it is nothing of the kind \cite{Poincare1898}. Establishing whether two distant events are simultaneous requires a synchronization procedure, and every such procedure carries non-trivial assumptions about the behaviour of signals or transported clocks. What had been taken for a datum turned out to be a construction, and recognizing this disclosed a freedom in how distant simultaneity might be defined---a freedom Einstein exercised in bringing Newtonian mechanics and Maxwell's electrodynamics into accord. The lesson is not that a particular assumption was mistaken. It is that an assumption operating with the authority of a datum had first to be recognized as an assumption, and that this recognition came not from further reflection on the formalism but from an analysis of what the relevant measurements actually involve. We return to this example in Section~\ref{sec:structure-quantum-practice}, where the framework it illustrates is developed. We contend that something analogous is called for in the case of quantum theory: that progress on the difficulties surveyed here can be sought not through a further move within the interpretation game, but from a different starting point. It is the aim of this paper to develop one and to show its value in a specific case.

The approach we propose brings together two methodological traditions whose affinity has been noted but not yet developed into a working method: the quantum reconstruction program and Husserlian phenomenology.\footnote{The convergence was argued for in \cite{berghoferHusserlMathematizationNature2020}, which both present authors co-wrote, and on which we build here. That paper established a thematic affinity: it showed that Husserl's analysis of the mathematization of nature and the reconstructive critique of the textbook formalism proceed from a common
diagnosis, and that phenomenology and reconstruction converge in their treatment of perspectivity and in their resistance to the reification of formal structure. What it did not offer was a methodology. The present paper takes that step: it specifies how the epoch\'e is to be carried out on a scientific practice, what
the resulting analysis discloses, and what conditions such an analysis must meet if it is to bear on the interpretation of a formalism. The contribution claimed here is accordingly not the pairing of the two traditions but its conversion into a procedure.} These are not independent contributions to be read in sequence. Reconstruction offers a disciplined alternative to the interpretation game: rather than starting from the textbook formalism and working outward, it starts from operationally grounded principles and derives the formalism from them. Phenomenology, we argue, supplies the philosophical framework that makes explicit what reconstruction is already doing implicitly---bracketing metaphysical overreach, returning to the structure of physical practice, and exposing how formal structures acquire meaning through that practice. The two traditions are thus mutually reinforcing: reconstruction gives phenomenology concrete scientific traction, while phenomenology provides the methodological self-understanding that reconstruction requires but does not supply from within its own technical resources. In what follows, we develop this claim in three steps. The remaining parts of Section~\ref{sec:interpretation-game} diagnose the interpretation game in more detail, identifying two structural biases---availability bias and normative preselection---that explain why the proliferation of interpretations resists resolution, and introducing the notion of cross-sphere tensions as the characteristic form taken by the resulting conceptual difficulties. Section~\ref{sec:reconstructive-phenomenological strategy} develops the alternative. It introduces the regressive orientation and the interpretation-free zone as the methodological starting point, shows how the Husserlian epoch\'e provides the concrete analytical procedure needed to implement and sustain that zone, articulates the three-sphere structure of quantum practice that the epoch\'e discloses, and explains how cross-sphere tensions are located and diagnosed within that structure. Finally, Section~\ref{sec:case-study} puts the framework to work through a detailed case study of identical particles, showing how the epoch\'e surfaces the sedimented conceptual commitments that generate the standard interpretive impasse, how the reconstructive derivation of the symmetrization postulate responds to what the epoch\'e brings to light, and how the conception of identical particles as potential parts, proposed in the light of that derivation, illustrates a metaphysics that is answerable to the full practice of quantum theory rather than imposed upon it.

\subsection{Two biases associated with the interpretation game}

The interpretation game is not merely contested---it is structurally biased in ways that sustain this continued contestation. Two such biases are particularly worthy of attention. We do not claim that they are jointly exhaustive of what generates interpretive divergence, and we would not expect any short list to be. They are the two whose effects are most pervasive, and---more to the point for what follows---the two that a change of methodological starting point can be expected to address.\footnote{The following discussion on interpretational biases builds upon the discussion in~\cite{Goyal2025a, Goyal2025d}.  In particular, see~\cite[\S2]{Goyal2025a} for (i)~examples of the availability biases discussed in the text, and (ii)~a discussion of the historical, disciplinary, and cognitive factors that underpin the availability biases.}

\begin{figure}
\begin{center}
\includegraphics[width=\linewidth]{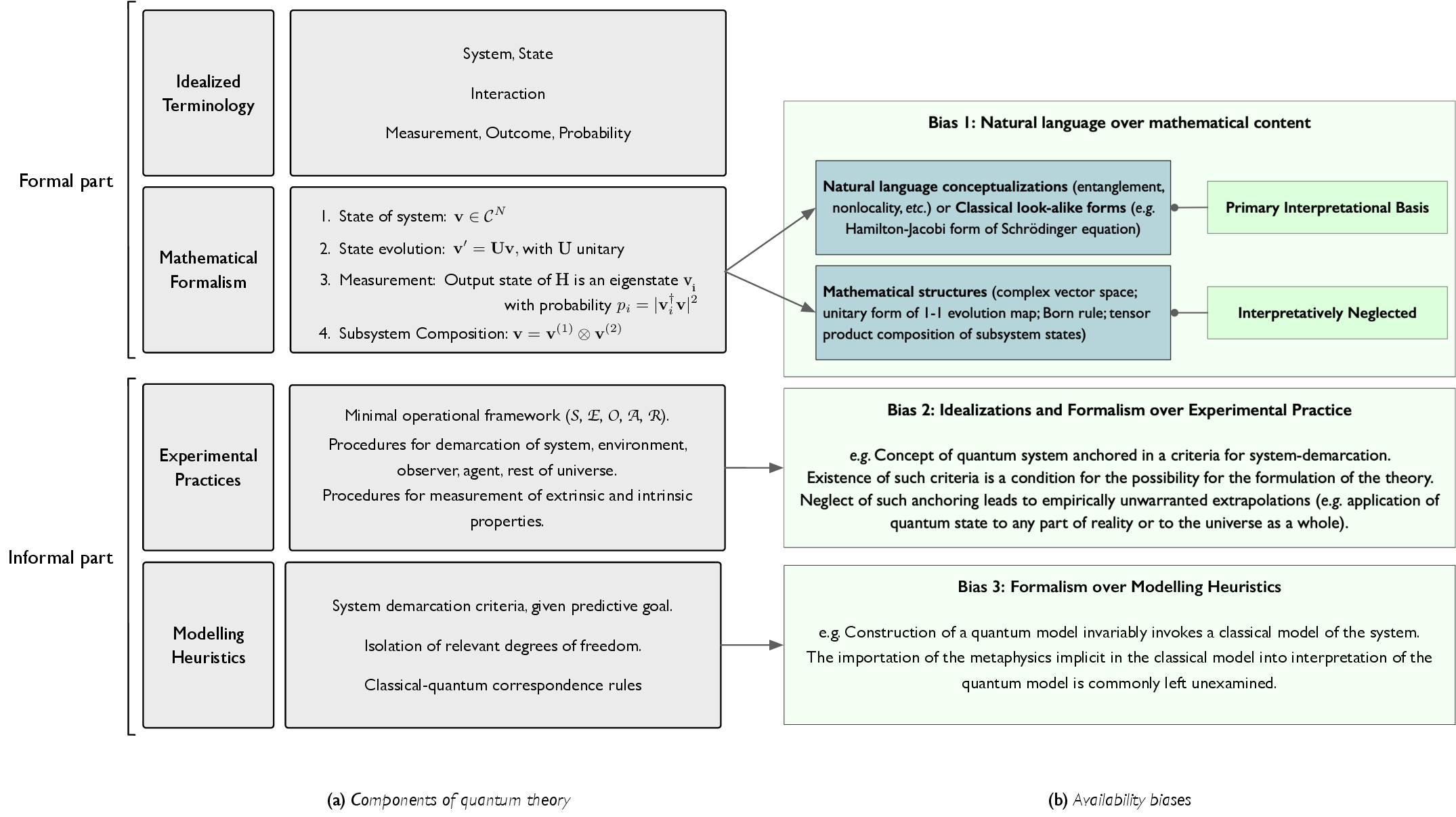}
\caption{\label{fig:availability-biases}\emph{Availability biases in the interpretation of quantum theory.} A physical theory can be roughly divided into a \emph{formal} part~(consisting of idealized terminology and mathematical formalism) and an \emph{informal} part~(consisting of experimental practices and modelling heuristics).  The experimental practices can be divided into (i)~a \emph{specification} of certain capabilities that must exist in order that the theory's general concepts can be applied; and (ii)~a set of \emph{experimental procedures} by which this specification is implemented.  The core of the specification is a minimal \emph{operational framework}, which requires that one make a distinction between \emph{system}~(S), \emph{environment}~(E), \emph{observer}~(O), \emph{agent}~(A), and~\emph{rest of the universe}~(R). How these distinctions are made will depend on modelling heuristics, which (i)~take into account past experience in modelling similar situations; and (ii)~the predictive goals that the model must fulfill.  The three indicated availability biases are widespread in interpretational practice.  The first systematically excludes consideration of the mathematical structures of the quantum formalism; the remaining two disregard the informal parts of the theory.  \emph{(The figure is an adaptation of Fig.~1 of~\cite{Goyal2025a}).}}
\end{center}
\end{figure}

The first is an \emph{availability bias}:~a systematic tendency to privilege those aspects of quantum theory most readily accessible to conceptual articulation, while sidelining others that resist immediate interpretive treatment~(see Fig.~\ref{fig:availability-biases}).
This bias has three closely related manifestations~\cite[\S2.2]{Goyal2025a}. The first is a \emph{natural-language bias}:~a systematic tendency to treat as interpretively central those parts of the quantum formalism that admit of articulation in natural language or classical look-alike form, while leaving the precise mathematical content either uninterpreted or subordinated to the schematic reading. Standard interpretations of the von Neumann axioms, for instance, reflect not the full mathematical structure---the representation of states as complex vectors in Hilbert space, the specific form of the transformation rules---but only what can be extracted by inspection of the natural-language component of the axioms, together with some of their well-known logical implications~(such as the existence of entangled states) expressible in words. And this automatically leads to an interpretation organized around concepts---such as measurement, collapse, or superposition---that feel, relatively speaking, intuitive precisely because they are expressible in natural language.  Similarly, the de Broglie--Bohm interpretation was introduced through a rewriting of the Schr\"odinger equation in a form symbolically isomorphic to the Hamilton--Jacobi equation, and its ontological picture was built from that look-alike rather than from the precise mathematical form~(in particular, the mathematical form of the so-called quantum potential) of the equation itself. In the first-order formulation now standard among its proponents, the quantum potential plays no fundamental role, since the guidance equation is fixed by the wave function; the example is accordingly meant to illustrate how a classical look-alike can shape the original motivation of an interpretation, not to characterize every formulation of it.

The second manifestation is the systematic \emph{neglect of experimental practice.} Interpretive approaches typically treat the formalism as a self-contained theoretical structure, while measurement, preparation, and intervention enter the discussion only indirectly, as mere sources of data to be accounted for by the theory.\footnote{\label{fn:newexp}The subordination of experiment to theory is not peculiar to quantum foundations; it was the general condition of philosophy of science that the New Experimentalists set out to correct. Hacking \cite{hackingRepresentingInterveningIntroductory1983} argued that experimentation has a life of its own, not exhausted by the testing of theory; Franklin \cite{franklinNeglectExperiment1986} developed an epistemology of experiment specifying how experimental results come to be warranted independently of the
theories they bear on; Ackermann \cite{ackermannDataInstrumentsTheory1985} and
Galison \cite{galisonHowExperimentsEnd1987} showed how instruments and experimental traditions sustain results across theoretical change. What is striking is how little of this correction has reached the interpretation of
quantum theory, where the formalism-first orientation has proved unusually durable. Cartwright's argument that predictive success rests on a patchwork of context-bound models rather than a unified ontology \cite{cartwrightHowLawsPhysics1983} belongs to the same corrective movement.} This obscures the extent to which quantum theory is fundamentally shaped by operational constraints arising from experimental practice itself---constraints that are constitutive of the formal structure the interpretation game seeks to interpret, not merely illustrative of it. A corrective is available in the form of an operational constraint on theorizing: a requirement that the notions a theory's postulates employ be answerable to what can be prepared and measured, rather than to what is supposed to underlie it. The term invites a misunderstanding that should be set aside at once. What is at issue is not operationalism in the sense associated with Bridgman, on which the meaning of a physical concept is exhausted by the operations used to measure it \cite{bridgmanLogicModernPhysics2023}; that doctrine has well-known difficulties, and nothing here depends on it. The requirement that a concept have operational significance is not the requirement that a set of operations fix its meaning, and the two have long been distinguished \cite{changOperationalism2021}. What the constraint governs is what a postulate may presuppose, not what its terms mean---a restriction on the premises of a derivation rather than a semantics. Why the operational level should serve as the base for such a derivation, rather than some other stratum of theory, is a question we take up in Section~\ref{sec:structure-quantum-practice} once the resources for answering it are in place. An operational constraint of this kind---attending to what is actually done rather than to what is assumed to underlie it---has a natural affinity with the phenomenological tradition, which similarly prioritizes rigorous description of experience and practice over theoretical postulation. We return to this connection below.

The third manifestation is the systematic \emph{neglect of modelling heuristics}---the tacit, practice-embedded knowledge of how to deploy the formalism in concrete physical situations. This knowledge is not explicitly transmitted by textbooks; rather it is acquired implicitly through textbook problems and by working alongside experienced practitioners, and it governs decisions about which idealizations to apply, which symmetries to exploit, and when classical scaffolding is being used instrumentally rather than literally.\footnote{The existence and irreducibility of this layer is among the best-documented findings of the practice turn in the history and philosophy of science. Polanyi's account of tacit knowing~\cite{polanyiPersonalKnowledgePostCritical2015} and Collins's studies of laboratory skill transfer---in which the capacity to build a working TEA laser proved transmissible only through personal contact with a laboratory that already possessed it \cite{collinsChangingOrderReplication1992}---established that competence of this kind resists codification in principle and not merely in practice. Galison \cite{galisonHowExperimentsEnd1987} documents its transmission through the informal dimensions of scientific training, and Kuhn's remarks on the role of end-of-chapter problem exercises \cite{kuhnSecondThoughtsParadigms1981} make the corresponding point about how theoretical formalisms are actually learned; for the engineering case, see Vincenti
\cite{vincentiWhatEngineersKnow1990}. Our claim is not that this layer has gone unnoticed, but that it has not been brought to bear on the interpretation of quantum theory.} Much interpretive work in the foundations of physics, conducted at some remove from laboratory and engineering practice, does not have ready access to this layer---and this is not a personal failing but a structural feature of how such work is typically conducted. 

In the framework developed in Section~\ref{sec:reconstructive-phenomenological strategy}, modelling heuristics play two roles. They are a principal point at which inherited conceptual commitments enter the formal description of an experimental situation, and hence a principal target of the analysis. But once their content has been made explicit, they can also supply premises. The charge against the interpretation game is accordingly not that it fails to use such heuristics, but that it leaves them unexamined, so that what enters through them---whether an unwarranted commitment or genuine physical content---goes unnoticed. The case study illustrates both roles: the persistence assumption enters through the heuristics by which track data are connected to formal representation, and it is there that the analysis locates it (Section~\ref{sec:identical-epoche}); while the condition that identical particles in mutually isolated subsystems behave as though their identicality were irrelevant is drawn from established modelling practice and enters the reconstruction as a premise (Section~\ref{sec:identical-tensions}).

Taken together, these three manifestations point in the same direction. The emphasis on natural-language interpretation encourages a focus on what the formalism can be made to say in discursive terms---what lends itself to narrative articulation---rather than on what is required to deploy and validate it in practice; the neglect of experimental practice distances interpretive discourse from the conditions under which the theory is validated; and the neglect of modelling heuristics removes the tacit practical knowledge through which theoretical claims are applied to concrete situations. The result is a conception of interpretation driven primarily by what can be readily conceptualized, rather than by what is required to make sense of how quantum theory is actually constructed, applied, and justified.

The well-known contemporary interpretations can be read as instantiating these availability biases to different degrees and in different ways; what follows is meant as illustration rather than as a comprehensive assessment. Those that universalize the unitary part of the quantum formalism, such as the Many Worlds and de Broglie--Bohm interpretations, demote the quantum measurement postulate to secondary or derived status, and thereby tend to treat experimental practice and modelling heuristics as secondary to a philosophical understanding of the theory---although deriving the measurement postulate does not by itself require neglecting either. In contrast, those that resist universalization and ascribe a key role to the observer~(such as the Copenhagen, London--Bauer, and QBist interpretations) acknowledge experimental practice, but only in its most abstract form. In addition,  the Copenhagen interpretation, with its emphasis on the irreducible role of ``classical concepts'', also accords some importance to modelling heuristics~(since these extensively invoke classical concepts and theories), but again without engaging with any specifics.  Finally, all of the above-mentioned interpretations are affected by the natural language bias---each leaves uninterpreted most of the mathematical structure of the quantum formalism, and moreover does so \emph{unsystematically} in the sense that the uninterpreted part is implicitly presumed to be interpretationally irrelevant.\footnote{See~\cite[\S4.3]{Goyal2025a} for  discussion of the natural language bias in connection with the Many Worlds and de Broglie--Bohm interpretations.}

The second bias is perhaps less pervasive among practicing physicists than within philosophical and foundational discourse, but it is very consequential in the latter context. \emph{Normative preselection} refers to the systematic influence of antecedent explanatory ideals on which elements of the formalism are treated as interpretively central. Interpretive projects typically do not approach the quantum formalism neutrally. They arrive with prior commitments about what a satisfactory physical theory ought to look like---what counts as intelligibility, what metaphysical costs are tolerable, what form a good explanation must take---and these commitments function as filters that preselect which aspects of the theory are elevated to foundational status or regarded as problematic. The result is that interpretive significance is assigned not on the basis of a prior descriptive analysis of quantum practice, but relative to explanatory priorities that are brought to the formalism from the outside.  It bears noting that these priorities are frequently traced to classical physics in a way that lends them more authority than the historical record supports. As observed above (fn.~\ref{fn:classical-benchmark}), the classical metaphysics by which quantum theory is measured was never the settled achievement it is now taken to have been; a preselection conducted in its name invokes a
consensus that did not obtain.

The measurement problem illustrates this with particular clarity. It is standardly presented as a single, well-defined problem awaiting a solution.  But what counts as the problem depends entirely on which explanatory ideals are operative. For approaches committed to the completeness and universality of unitary dynamics, the problem is to explain how definite outcomes arise within a framework that never produces them at the level of the state. For approaches that supplement the formalism with additional variables or mechanisms, the problem barely registers as such---it is preempted by the ontological picture that motivates the supplementation in the first place. For agent-centered approaches, measurement is foundational, not problematic---the so-called measurement problem dissolves once one renounces the demand for a God's-eye view of what happens independently of any observer.  Same formalism, same experimental phenomenon---but three different responses, generated by three different sets of prior commitments, to the concept of measurement.  Normative preselection is not just shaping which elements of the formalism are foregrounded; it is shaping what counts as a foundational or as problematic in the first place.

Availability bias and normative preselection reinforce one another. Availability bias determines what gets attended to---which layers of quantum practice are visible to interpretive analysis.  Normative preselection determines which of these visible elements are treated as foundational or problematic.  Together, they account not merely for the proliferation of interpretations, but why the proliferation resists resolution:~the way the interpretation game is structured tends to generate divergence rather than convergence. More precisely, otherwise sophisticated interpretive strategies talk past one another not because they disagree about the answer to a shared question, but because normative preselection has caused them to pose different questions in the first place.\footnote{A representative illustration: critics of QBism argue that its anti-representationalism renders quantum theory explanatorily impotent, since reducing theoretical content to subjective degrees of belief severs all connection to the objective external world that physics is supposed to explain \cite{timpsonQuantumBayesianismStudy2008, brownRealityWavefunctionOld2019, earmanQuantumBayesianismAssessed2019}. But this objection only lands if one has already accepted that the objective external world, construed in a particular way, is the relevant explanandum. QBism rejects that presupposition. The result is not a disagreement about quantum theory but a collision between two differently pre-structured questions---exactly the impasse that normative preselection produces.} Adding further interpretations to this landscape does not dissolve the problem; it tends to reproduce it. Recognizing this is what motivates the alternative developed in this paper.

\section{The reconstructive-phenomenological strategy}
\label{sec:reconstructive-phenomenological strategy}

The diagnosis offered in the previous section points toward a specific kind of remedy. If the interpretation game fails not through lack of ingenuity but due to limitation of its fundamental methodological commitment---beginning with the textbook formalism and constructing metaphysical intelligibility around selected parts of it---then what is needed is not a better interpretation but a new methodology. The question becomes: if it is not the textbook formalism that can serve as the starting point of our efforts to understand quantum theory, what can? 

Our answer is: not the formalism, but the \emph{practice}. Quantum theory is not merely a set of equations and postulates; it is a stabilized and extraordinarily successful practice that encompasses experimental procedures, modelling heuristics, standards of confirmation, and the tacit knowledge required to connect theoretical reasoning with empirical outcomes\cite[\S2.1]{Goyal2025a}. This practice is what establishes the empirical warrant of quantum theory, not the formalism alone. And it is this practice---in its full scope, not filtered through the availability bias or shaped by normative preselection---that constitutes the genuine fixed point from which inquiry ought to begin.\footnote{Taking \emph{practice} as the unit of analysis raises an immediate methodological question: how can interpreters gain adequate access to those parts of quantum practice in which they do not themselves  participate? The difficulty is general to any practice-oriented approach, but it presses with particular force on a phenomenological one. Phenomenological description is first-personal in a way that ethnographic and historical methods are not: it aims to articulate how a situation is given to someone engaged in it, and it cannot straightforwardly fall back on third-person observation when that perspective is unavailable. Yet philosophers of physics are rarely practising physicists, and a description of practice not anchored in the practitioner's own perspective risks reproducing exactly the idealized picture that the appeal to practice was meant to displace. One of us has argued elsewhere that this difficulty admits of no clean solution, and that the most promising route lies in sustained dialogical engagement with practitioners, aimed at what Collins calls \emph{interactional expertise}---command of the language and conceptual practices of a specialist domain acquired through immersion and conversation rather than through performing its activities
\cite{wiltscheChallengeExpertExperience2025, collinsRethinkingExpertise2009}. The present paper is itself a product of such engagement.}

In taking practice rather than formalism as the unit of analysis, we are not proposing anything new about scientific inquiry as such. The move is the defining commitment of what is commonly called the \emph{practice turn} in the history and philosophy of science---though the editors of an influential survey rightly prefer to speak of practice \emph{trends} in the plural, since neither a
single point of origin nor a unified doctrine can be identified \cite[p. 1-43]{solerSciencePracticeTurn2014}. Since the mid-1970s, work in this vein has established from several directions at once that the epistemic life of the sciences cannot be reconstructed from their formal products alone: in the sociology of scientific knowledge and in laboratory ethnography \cite{collinsChangingOrderReplication1992, latourLaboratoryLifeConstruction2013,
knorr-cetinaManufactureKnowledgeEssay1981}; in the New Experimentalism discussed above (n.~\ref{fn:newexp}); and, earlier in the twentieth century, in Fleck's analysis of thought collectives
\cite{fleckGenesisDevelopmentScientific1981} and Polanyi's of tacit knowing \cite{polanyiPersonalKnowledgePostCritical2015}. More recent programmatic statements have consolidated these findings into a research agenda under the banner of \emph{philosophy of science in practice} \cite{ankenyIntroductionPhilosophyScience2011}.

Our contribution is accordingly not the discovery that practice matters, but a specific use of that insight in a domain where it has had remarkably little impact. The interpretation of quantum theory has remained, to a degree that is striking given the maturity of this literature, a formalism-first enterprise; the exceptions, such as Wallace's critique of ``orthodox'' quantum mechanics noted in Section~\ref{sec:interpretation-game}, are recent and few. What the present paper adds is not a further demonstration that practice is constitutive, but an account of how the analysis of practice can be disciplined enough to bear on foundational questions: which of its strata can ground a derivation of the formalism, and when such an analysis has gone far enough for the formal task at hand. We return to this in Section~\ref{sec:practice-literature}.

This shift in starting point defines what we call a \textit{regressive} orientation.\footnote{The term "regressive" has a long methodological history that is worth briefly acknowledging. Kant introduced this term in the \textit{Prolegomena to Any Future Metaphysics} (1783) precisely to distinguish a mode of inquiry that "starts from what is sought as if it were given, and ascends to the conditions under which it is possible" \cite[p. 28]{hatfieldImmanuelKantProlegomena2004} from the synthetic or progressive method that moves deductively from established principles to conclusions. Hilbert later gave the concept a precise mathematical application: in his lectures on \textit{Nature and Mathematical Knowledge} (1919/20), he distinguished the progressive task of mathematics---developing systems of relations and investigating their logical consequences---from the regressive task of determining the conditions of a theory on the basis of a clear distinction between suppositions and logical consequences. For Hilbert, this regressive task found its ``perfect expression'' in what he called the axiomatic method, understood not as the deductive presentation of an already established system but as the procedure for discovering and marking its starting points \cite{hilbertNaturUndMathematisches1992}. Both uses converge on the sense intended here:~regressive analysis names the inquiry that works backward from a stabilized practice to the conditions that make it possible. For a historical survey, see \cite{peckhausRegressiveAnalysis2002}. The regressive orientation has an obvious neighbour in the neo-Kantian conception of philosophy of science, which takes the fact of science as its
starting point and asks back to the conditions of its possibility---a procedure whose kinship with the one described here is close enough to be worth marking. Cohen and the Marburg school made this the defining method of philosophical reflection on the exact sciences, and the approach was applied to the physics of the early twentieth century with considerable sophistication, most notably by Cassirer; for the history, see Ryckman
\cite{ryckmanReignRelativityPhilosophy2005}. A substantial body of recent work has renewed the transcendental approach to modern physics by recovering its method rather than its historically specific results \cite{bitbolConstitutingObjectivityTranscendental2009}, and the present paper belongs in that broader current. Where our emphasis differs is in what the regress terminates in. Transcendental analyses of physical theory have
characteristically sought the conditions under which objectivity is constituted within a theory. Our concern is with what a stabilized experimental practice presupposes, and with the further requirement that what the analysis discloses be capable of grounding a derivation of the formalism---a requirement that gives the regress a stopping point relative to a given formal task, as Section~\ref{sec:practice-literature} explains.} Regressive analysis begins from the fact that a stable and successful practice already exists, and asks back to the operational, conceptual, and experiential conditions that make this practice possible. In contradistinction to how the interpretation game is typically played, the explanatory direction is reversed.\footnote{The interpretation game proceeds \emph{constructively} in the sense of taking the textbook formalism as given and attempting to build a metaphysical picture around selected parts of it. Regressive analysis inverts this order, moving not from formalism toward meaning but from functioning practice toward the conditions that make the formalism applicable in the first place.} Instead of moving from formal structure toward metaphysical meaning, one inquires into what must be in place for the formalism to function as it does---for predictions to be made, measurements to be implemented, outcomes to be registered and communicated, and results to be integrated into a shared body of knowledge.

Our regressive orientation has an immediate consequence for what counts as evidence. In the interpretation game, the relevant evidence is whatever is encoded in the textbook formalism; the rest of quantum practice enters the discussion only indirectly, as something the interpretation must accommodate, if at all. In regressive analysis, the \emph{full practice is the evidence}, and this includes the modelling heuristics that are never written down in textbooks, the experimental procedures that fix what the formalism can and cannot express, and the standards of confirmation that govern how theoretical outputs are compared with empirical outcomes. Restricting attention to the formalism alone, from this perspective, is not a neutral methodological choice; it is precisely the availability bias identified in Section~\ref{sec:interpretation-game}, now recognized as a structural feature of the formalism-first orientation rather than a contingent oversight.

The regressive orientation just described requires a concrete methodological implementation. If the full practice of quantum theory---rather than the textbook formalism alone---is to serve as the evidential base, then the inquiry must begin with a disciplined effort to survey that practice without allowing interpretive commitments to determine in advance which of its elements are foundational and which are peripheral. This is the role of what one of us has elsewhere called an \emph{interpretation-free zone}.\footnote{The concept is introduced and developed in detail in~\cite[\S2.4]{Goyal2025a}.  What follows draws on this account, but embeds the idea within the broader methodological framework of the present paper.}

The interpretation-free zone is not a claim that interpretation is illegitimate, nor a demand that it be abandoned. It is a sequencing principle: before interpretive questions are posed, the interpreter ought to undertake a systematic descriptive appraisal of everything that is required to make quantum theory function as an empirically validated practice. This includes not only the mathematical formalism but also the operational framework that connects to experience---the partitioning of physical reality into system and non-system, the procedures by which measurements are implemented, the assumptions implicit in experimental design; and the modelling heuristics through which the formalism is actually deployed in concrete physical situations. It includes, equally, the standards of confirmation that govern how theoretical outputs are compared with empirical outcomes, and the tacit, practice-embedded knowledge that is transmitted not through textbooks but through apprenticeship and sustained engagement within the relevant experimental and theoretical traditions. The interpretation-free zone demands that none of these elements be ranked, filtered, or discarded prior to a careful descriptive inventory, and that the results of this inventory be made explicit rather than left to operate as unexamined background assumptions.

The rationale for this demand connects directly to the diagnosis offered in Section~\ref{sec:interpretation-game}. The two biases identified there---availability bias and normative preselection---are not merely tendencies that happen to afflict particular interpreters; they are encouraged by the formalism-first starting point itself, which makes them difficult to correct from within. The interpretation-free zone is designed to counteract both. By requiring that the full practice be surveyed before interpretation begins, it resists the availability bias that privileges whatever is most readily expressible in natural language or most visible in the textbook presentation. And by refusing to assign interpretive significance on the basis of antecedent explanatory ideals, it neutralizes the normative preselection that causes otherwise sophisticated approaches to pose different questions under the guise of answering the same one. In this sense, interpretation-free zone is not an additional methodological recommendation layered on top of the regressive orientation; it is the regressive orientation made operational.

An obvious question remains: how is such an interpretation-free zone to be achieved and maintained in practice? The demand to suspend interpretive commitments while faithfully describing the full scope of quantum practice is methodologically exacting, and it would be naive to suppose that it can be satisfied by a simple act of intellectual will. The difficulty is not merely psychological but structural: the layers of theoretical commitment, explanatory expectation, and conceptual habit that shape how quantum theory is understood are deeply sedimented in the training, language, and self-understanding of its practitioners. Textbook presentations are not neutral codifications of practice either; they embed specific ontological and epistemological assumptions that have become invisible precisely because they are ubiquitous.\footnote{On the non-neutrality of science textbooks with respect to ontological and epistemological assumptions, see \cite{blachowiczHowScienceTextbooks2009}.} What is needed, therefore, is not merely the intention to suspend interpretive commitments but a disciplined method for doing so---one that can make the layers of sedimented commitment visible and hold them in abeyance without simply denying or ignoring them. It is here that phenomenology enters the picture, not as an external philosophical commentary on reconstruction but as the methodological resource best suited to articulate and sustain the interpretation-free zone from within.

\subsection{The epoch\'e and the interpretation-free zone}
\label{sec:epoche-interpretation-free-zone}

The methodological resource phenomenology contributes here is the \emph{epoch\'e} and the closely related operation of \emph{phenomenological reduction}.\footnote{To be absolutely clear on terminology: The epoch\'e names the suspensive act itself: the disciplined bracketing of assumptions that ordinarily govern inquiry without appearing as assumptions at all. The phenomenological reduction names what this suspension makes possible: the positive redirection of attention toward the conditions and structures through which what is given becomes given in the way that it does. The epoch\'e clears the ground; the reduction is the inquiry that proceeds on that cleared ground. In practice the two are often run together, since the suspension has no purpose apart from enabling the reorientation, but the distinction matters for understanding what each contributes. Cf., for more details, \cite{luftHusserlsTheoryPhenomenological2004, vinciniEpocheReductionMethods2025}.} In Husserlian phenomenology, the epoch\'e names a disciplined suspension of what Husserl calls the \emph{natural attitude} \cite[§§ 27--33]{husserlIdeasPertainingPure1982}: the unreflective orientation in which the world is taken to be simply there as a mind-independent domain of objects, structured by tacitly accepted assumptions about causation, existence, persistence, and explanation. In its fullest philosophical form, the epoch\'e reaches further than is needed here: it targets the most basic assumptions through which any experience of a world becomes possible at all, what philosophers call the transcendental conditions of world-experience as such. What is relevant in the context of this paper is a more specific layer of the natural attitude: the unreflective acceptance of the theoretical and ontological commitments that govern scientific practice from within, without ever presenting themselves as commitments open to examination. In the natural attitude of the working scientist, these assumptions do not function as hypotheses to be evaluated; they rather operate as background convictions---what one of us has elsewhere called \emph{incorrigible admittances} \cite{PantazakosWiltscheLifeworld2026}---that make practice possible without interruption. The epoch\'e, applied at this level, does not deny or refute these assumptions. It \emph{brackets}\footnote{The metaphor of ``bracketing'' has its roots in Husserl's mathematical training, specifically in the concept of absolute  value---the notation for which, $\lvert x \rvert$, was introduced  by Husserl's teacher Karl Weierstrass. The absolute value of a real number disregards its sign: $\lvert 3 \rvert = \lvert {-3} \rvert = 3$.  Analogously, to bracket an assumption is not to deny it but to set  aside its positive or negative valence---its claim to truth or falsity---in order to attend to what is given independently of any such commitment. The mathematical provenance is worth noting because it makes precise the logical structure of the operation: bracketing is a form of neutralization, not negation.} their automatic authority, thereby making them visible as assumptions rather than allowing them to govern inquiry from behind the scenes.

To see what this means concretely within scientific practice, consider the use of a cloud chamber in experimental particle physics. For a trained experimentalist, observing the chamber is not experienced as seeing a complex arrangement of vapor, droplets, and curved tracks. The experimentalist rather straightforwardly sees \emph{a decaying kaon}---an event immediately apprehended as an instance of a well-defined physical process. This way of seeing is not the result of an explicit inference performed at the moment of observation; it is the expression of a deeply sedimented practical orientation in which theoretical knowledge, instrumental familiarity, and perceptual skill have fused into a unified mode of access. What is given in perception is already fully articulated in terms of theoretical entities, causal processes, and ontological commitments. Performing the epoch\'e with respect to this situation means suspending the automatic identification of what is seen with what is theoretically posited. Once this identification is put out of action, a contrast becomes visible: between the high-level theoretical description~(`a decaying kaon') and what is perceptually given in a more basic sense---\emph{discrete droplets in the chamber.} The point is not that the latter description is more "real" than the former, but that the distance between them reveals how much interpretive work is ordinarily accomplished without reflection.

The bracketing can be carried further. Consider the taken-for-granted transparency of the apparatus itself—the assumption that the cloud chamber functions as a neutral window onto microscopic processes. Once this assumption is bracketed, what comes into view is the extent to which the apparatus is not merely a passive conduit but a material structure whose operation depends on specific conditions: the thermodynamic state of the supersaturated vapor, the calibration procedures that correlate track geometry with particle properties, and the background knowledge required to distinguish signal from artifact. These conditions are not ancillary to the observation; they are constitutive of what can show up as a datum in the first place. What the trained experimentalist registers as a particle track is already the product of a complex material and epistemic arrangement—but this arrangement is ordinarily invisible precisely because its functioning is taken for granted. The epoch\'e is what makes it visible.

At a still deeper level, one can bracket the assumption that similar experimental setups yield comparable results, that outcomes can be recorded and communicated intersubjectively, that the formal tools used to describe these outcomes are suited to the phenomena at hand. Each of these assumptions plays a constitutive role in making the observation of ``a decaying kaon" possible, yet none is ordinarily made explicit within ongoing practice. The phenomenological reduction consists in systematically attending to these layers: not in order to strip practice of its meaning, but in order to disentangle what is given at each level from the interpretive and theoretical structures that have become habitual. 

Phenomenology provides a systematic vocabulary for distinguishing these layers (cf., for example, the helpful overview in \cite{rodemeyerLevelsEmbodimentHusserlian2020}). At the most basic level, there is what phenomenologists after Husserl call \emph{hyletic givenness}:\footnote{Two qualifications are in order. First, the concept of hyletic data is itself contested within phenomenology: whether there is a genuinely pre-intentional sensory stratum of the kind Husserl postulates, or whether all givenness is already intentionally structured from the outset, remains an open question (see, e.g., \cite{willifordHusserlsHyleticData2013}). Second, even setting this debate aside, calling the cloud chamber droplets hyletic data is a terminological liberty: as spatiotemporally organized and visually discriminated objects, they are already the product of constitutive operations that precede explicit theoretical interpretation. What we mean by invoking hyletic givenness at this level is simply the contrast between what is perceptually available prior to theoretical identification and what is posited by the theoretical description---not a claim about genuinely pre-intentional sensory material. We adopt the terminology for brevity, with this proviso in mind.} the sensory material that is present prior to any interpretive organization---in the cloud chamber case, the discrete droplets as they are concretely perceived. Upon this, \emph{passive synthesis} operates beneath deliberate attention: associations, habituations, and sedimented patterns that organize sensory material into recognizable configurations---the practical orientation through which the experimentalist's perception is already shaped by training and instrumental familiarity, without any explicit inference being performed. At the level of \emph{active constitution}, the experiencing subject explicitly identifies and classifies what is given---subsuming what is seen under theoretical categories, as when the experimentalist judges that this particular configuration is a decaying kaon. Finally, \emph{intersubjective sedimentation} names the process by which individually constituted meanings become stabilized across a community of practitioners: shared calibration standards, agreed-upon experimental protocols, and the tacit norms that govern what counts as a competent observation. The cloud chamber example traversed all four levels, and the successive bracketing operations performed there consisted precisely in making each level visible by suspending the automatic authority of the one above it.

What the interpretation-free zone requires, in sum, is a method, and the epoch\'e supplies one. Without a method for making sedimented commitments visible and holding them in abeyance, the demand to adopt a descriptive stance towards the full practice of quantum theory remains an ideal that cannot be reliably implemented. The epoch\'e transforms it into a concrete analytical procedure that can first be performed and then communicated.\footnote{The idea that something like an epoch\'e can be operative within physical inquiry itself is not without historical precedent. Heisenberg's "reduction to observables" \cite{Heisenberg1925}---his insistence on grounding quantum mechanics exclusively in relationships between measurable quantities---has been read by Bitbol as exhibiting the two-step structure of epoch\'e and phenomenological reduction: first a suspension of prior ontological pictures, then a redirection of attention toward the operational foundation of measurement and symbolization \cite{Bitbol2020}. This proto-epoch\'e within physics was motivated by precisely the kind of pressure the epoch\'e is designed to handle: metaphysical assumptions that had become untenable in the face of new phenomena and that needed to be held in abeyance before a new theoretical framework could be built.} And crucially, it does so without collapsing into naive operationalism or crude empiricism: the suspended commitments are not rejected but rendered available for subsequent examination on their own terms.\footnote{As we have indicated, the epoch\'e as deployed in this paper does not reach the depth aimed at in transcendental phenomenology. Husserl's transcendental reduction pushes further: it brackets not only the theoretical superstructure of objective science but the natural attitude itself in its entirety, redirecting attention toward the constitutive achievements through which even the most basic features of world-experience---spatiality, temporality, intersubjectivity---are built up. For the purposes of understanding quantum practice, we do not need to go that far. What is appropriate here is closer to what Husserl himself describes in the \textit{Crisis} as the "epoch\'e of objective science" \cite[p. 135]{husserlCrisisEuropeanSciences1970a}: a suspension of the theoretical and metaphysical commitments of objective science that allows the level of operations on macro-objects in space and time---and the experiences associated with them---to come into view as the uninterpreted base from which quantum theory takes its departure. From a transcendental perspective, this base layer is itself already the product of multiple layers of constitution and is therefore not a final ground. But for the regressive inquiry undertaken here, it is the appropriate stopping point.}

\subsection{The structure of quantum practice}
\label{sec:structure-quantum-practice}
\begin{figure}
\begin{center}
\includegraphics[width=0.75\linewidth]{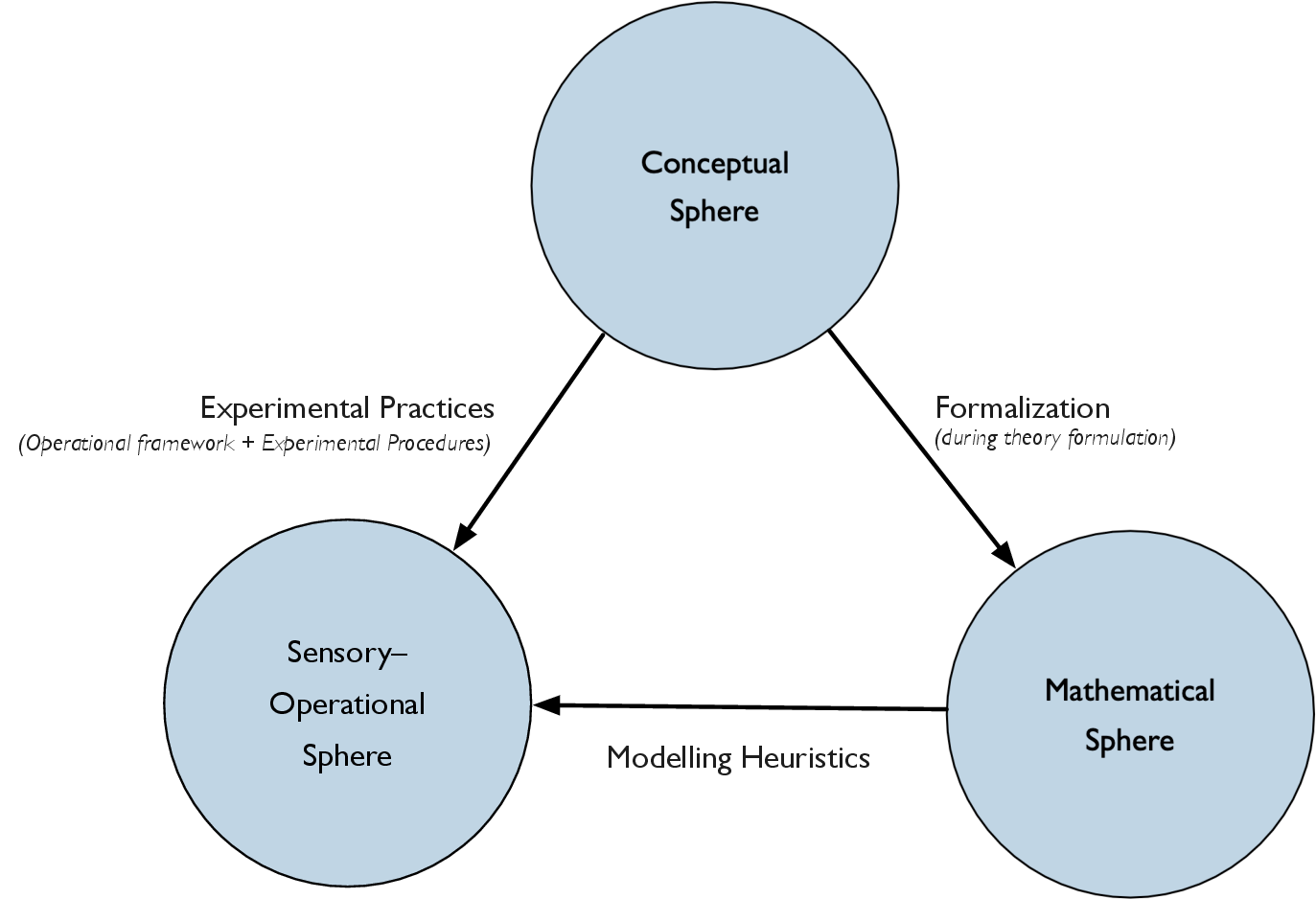}
\caption{\label{fig:three-spheres}\emph{Three spheres of experience in quantum practice.} Quantum practice can be resolved into three interconnected spheres of practice---(i)~\emph{Conceptual sphere:} Overarching desiderata of the practice, idealized concepts, metaphysical and theoretical axioms, principles, and informal notions;  (ii)~\emph{Mathematical sphere:}  Mathematical structures of the theory, expressed within formal language of Hilbert spaces and probability theory;  (iii)~\emph{Sensory--operational sphere:} Sensory and motor capabilities of agents, augmented by experimental tools.  These spheres are interconnected---(a)~\emph{Formalisation:}  During its  developmental stage, the theory's mathematical structure is partially determined by the contents of the conceptual sphere, guided by existing experimental evidence. (b)~\emph{Experimental Practices:}  An \emph{operational framework} specifies the fundamental distinctions~(\eg system, environment, observer) the experimenter must be capable of making, and the capabilities~(\eg how to measure the mass of a quantum particle) that the experimenter must possess; while a set of \emph{experimental procedures} realize these capabilities and distinctions.  (c)~\emph{Modelling heuristics:}  A set of heuristics guide the proper application of the mathematical formalism to specific physical situations of interest, \eg guiding how to suitably demarcate the `system' given a predictive goal.}
\end{center}
\end{figure}

When the epoch\'e is directed at quantum theory, its first result is not a thesis but a descriptive finding: the practice that constitutes the evidential base of quantum theory is not homogeneous but exhibits a layered internal architecture. In what follows, we articulate this architecture in terms of three interrelated but irreducible \emph{spheres of experience}~(see Fig.~\ref{fig:three-spheres}); and we show that these spheres differ systematically in their \emph{degree of givenness} and their \emph{degree of conceptual load}---two axes whose inverse relation, as we shall argue, has direct consequences for how reconstructive inquiry must proceed.

The first sphere is \emph{conceptual}: it encompasses the principles, theoretical notions, and explanatory ideals through which quantum theory is understood and applied. Its content is not exhausted by explicitly held doctrines. As we shall see in more detail later, much of it operates as a tacit background orientation---assumptions so thoroughly absorbed into the vocabulary and notational conventions of the theory that they are no longer experienced as assumptions at all. A concept like particle, for instance, does not typically present itself to the practitioner as a metaphysical commitment. Yet embedded in it are presuppositions of persistence and reidentifiability that have no straightforward grounding in quantum theory's mathematical structure, and that generate real difficulties once interpretation begins in earnest. The conceptual sphere is therefore the domain in which sedimented meaning---accumulated through the history of physics and carried forward in language and notation---can quietly shape the interpretive situation before any explicit philosophical stance is adopted.

The second sphere is \emph{mathematical}: it comprises the formal apparatus of quantum theory---state spaces, transformations, compositional rules, and the probability calculus that connects theoretical descriptions to empirical predictions. The mathematical sphere is not merely a notational convenience overlaid on independently intelligible physical content. In quantum theory, the mathematical structure carries physical meaning that cannot be fully recovered in natural-language paraphrase---a point obscured by interpretive approaches that treat the formalism as a fixed backdrop awaiting conceptual illumination.

The third sphere is \emph{sensory-operational}: it encompasses the part of experience directly involved in the concrete implementation of quantum theory as an empirical practice---the partitioning of physical situations into system and environment, the design and calibration of measurement apparatus, the procedures of preparation and detection, and the registration and communication of outcomes. This sphere is the site of theory's contact with immediate sensory experience, and it is here that the operational constraints foregrounded by reconstruction programs have their origin. It is also the sphere most systematically neglected by the interpretation game, for the reasons diagnosed in Section~\ref{sec:interpretation-game}: the availability bias privileges what is linguistically and formally articulable over what is embedded in laboratory practice and instrumental know-how.

The three spheres are not equally exposed to the kind of unreflective theoretical commitment that the epoch\'e is designed to make visible. To see why, it is useful to distinguish two axes along which the components of quantum practice can be assessed. The first is the \emph{degree of givenness}: the extent to which an experience or finding is present directly in the experience itself, rather than as the result of inference or as part of an anticipated horizon. The second is the \emph{degree of conceptual load}: the extent to which an experience or finding depends, implicitly or explicitly, on prior commitments, whether these are everyday assumptions embedded in natural language and ordinary models of reality, or more specifically scientific or metaphysical ones. Two further properties are easily run together with these and should be kept apart. Intersubjective agreement belongs to neither axis: agreement can rest on shared training and shared theory as much as on directness of presentation, and directness does not by itself confer reliability. Nor is suitability as a premise for reconstruction built into either axis; it is what the ordering of the axes is meant to inform (Section~\ref{sec:practice-literature}), not something the axes presuppose. The two axes of degree of givenness and conceptual load are not independent, but rather stand in an approximately inverse relation to one another. The more directly and unambiguously something is given, the less it tends to depend on prior commitments to be accessible as a datum; and conversely, the more an experience requires prior commitments to be intelligible as such, the less directly it presents itself.\footnote{In phenomenological terms, the axis of givenness draws on the distinction between \emph{self-givenness} and \emph{co-givenness}: what is self-given is present ``in the flesh'' in the act itself, while what is co-given is present only as the horizon of motivated anticipations that accompany the act without themselves being directly presented. On the Husserlian view we follow, self-givenness is a source of justification, but a defeasible and graded one: perceptual evidence is presumptive, open to correction by further experience, and itself the outcome of constitutive achievements. It confers no foundational privilege and is not independent of background commitment, which is why the privilege we claim for the sensory-operational sphere is dialectical rather than foundational (see below). What the distinction does mark is that co-given content depends more heavily on the background commitments that structure the horizon, which is why it tracks conceptual load. For elaboration, see \cite{berghoferCoPresentationalCharacterPerception2019b}.}

The history of physics offers pointed illustrations of this inverse relation. Consider Poincar\'e's operational analysis of simultaneity~\cite{Poincare1898}. Local simultaneity---the coincidence of two events at the same spatial location---presents itself with a high degree of givenness: it is directly observable, intersubjectively unambiguous; its denial would dissolve the very practice of spatiotemporal coordination of events. Distant simultaneity, by contrast, scores lower on givenness: its establishment requires a definite synchronization procedure, and implicit in any such procedure are non-trivial assumptions about the behavior of signals or transported objects\cite[\S2.2.2.3]{Goyal2025a}. What Poincar\'e's analysis revealed is precisely that this gap between local and distant simultaneity had been papered over by an inherited assumption---that distant simultaneity is as directly given as local simultaneity.  Making the gap explicit thereby revealed that one has a certain \emph{freedom} in how one defines distant simultaneity, a freedom which Einstein brilliantly exercised within his special theory of relativity to bring Newtonian mechanics and Maxwell's electromagnetism into concordance. The foundational insight, in other words, consisted in recognizing that what had long been presumed to be a datum of high givenness was, in fact, a theoretical construction of high conceptual load.

Applied to the three spheres, the framework of degree of givenness and conceptual load yields an ordering that is not intrinsic to the spheres themselves but reflects the extent to which each can be engaged at a minimally loaded level. In the sensory-operational sphere, load can be reduced by attending to those features of experimental experience that present themselves with the greatest directness and ease of communication---the geometrical properties of macroscopic objects, the local coincidence of events, the spatial configuration of tracks or detector responses---rather than to descriptions that already carry a full theoretical identification. The difference between "a sequence of closely-spaced bubbles" and "a decaying kaon" illustrates the range: both are descriptions of what the sensory-operational sphere delivers, but they sit at very different positions on the two axes. The regressive orientation consists, at this level, in the disciplined effort to begin from the more directly given end of that range. 

In the mathematical sphere, load enters not through the formal structure itself---a pure formal system, in the limit, carries almost no conceptual commitments of its own---but through the semantics that connect symbols to physical situations. The indices of a wavefunction of a many-body quantum system, for instance, are standardly read as particle~(or subsystem) labels, yet this reading carries the classical commitment to individual persistence into the understanding of the formalism before any interpretive work begins.  What reconstruction does, from this perspective, is precisely to reduce that load: by deriving the formalism from operationally motivated postulates, it re-grounds the symbols in minimally loaded sensory-operational statements rather than allowing them to inherit their meaning from classical conceptual commitments.  Concretely, this means that postulates are to be formulated, as far as possible, in terms such as preparation, measurement, and outcome, which refer to the sensory-operational sphere, rather than in terms such as property, causal influence, or information, which carry commitments from the conceptual sphere into the premises of the derivation, unless these are themselves directly tied to operational primitives.

It is worth being precise about what this re-grounding accomplishes, since it is easily mistaken for a reduction of mathematical content to what can be measured. Husserl's analysis of geometrical idealization in the \textit{Crisis} supplies the required distinction. Geometrical idealities, on that account, arise from an open series of practical perfectings---the smoothing of surfaces, the straightening of edges---but they are not the terminus of that series. The ideal
plane is a limit-shape, approached by every such perfecting and delivered by none; its sense is founded in those activities without being exhausted by them \cite[\S 9]{husserlCrisisEuropeanSciences1970a}. What Husserl identifies as pathological is accordingly not idealization, which is an achievement without which theoretical physics would be impossible, but the forgetting of its founding: once the idealities are handed down as a self-subsistent domain, the practical achievements that conferred their sense become invisible, and the mathematized garb comes to be taken for the world it was devised to describe. Reconstruction, so understood, does not reduce the formalism to operational content. It keeps the founding recoverable. The demand is not that every symbol answer to a measurement, but that the derivation make explicit what practical achievements its postulates presuppose---so that when the formalism is later extended, or applied in conditions its authors did not anticipate, the question of whether those presuppositions still hold remains one that can be asked \cite{IslamiWiltsche2025}.

The conceptual sphere, by contrast, is the most resistant to load-reduction. Its content---the explanatory ideals, ontological expectations, and descriptive categories through which quantum theory is understood---was formed in a scientific culture for which classical mechanics provided the default template, and natural language itself imports ontological commitments that enter without announcement and resist detection precisely because they operate through the medium in which inquiry is conducted. It is for this reason that the conceptual sphere is already treated as the most suspicious in the self-understanding of reconstruction programs: the regressive orientation is, among other things, a disciplined refusal to let that sphere set the terms of inquiry before the evidential base has been engaged at its most directly given level.

Yet this ordering does not imply independence. The three spheres are interrelated in the strong sense that the functioning of each depends on its connection to the others: conceptual commitments shape which mathematical structures are regarded as physically significant; the mathematical formalism determines the space of possible predictions; and the sensory-operational sphere fixes the conditions under which those predictions are put to the test. This connection is not direct at every point, however. Between the spheres, two further elements function as connective tissue. Modelling heuristics mediate between the mathematical and sensory-operational spheres: they are the practical know-how through which the highly idealized structures of the formalism are brought to bear on concrete experimental situations, bridging the gap between mathematical objects and laboratory configurations. Operational-experimental practices, on the other hand, mediate between the conceptual and sensory-operational spheres: they are the structured routines through which raw experimental experience is organized, reported, and rendered interpretable in theoretical terms. One never moves directly from high-level mathematics to the sensory sphere, or from the sensory sphere to conceptual commitments, without these intermediate layers doing significant work. At the same time, the spheres are irreducible---none can be derived from or absorbed into the others without remainder. The conceptual sphere is not simply a gloss on the mathematics, nor is the sensory-operational sphere merely an application of the formalism. Each contributes a distinct mode of sense to the overall practice, and the coherence of the practice depends on the structured alignment among all three.

The cloud chamber example in Section~\ref{sec:epoche-interpretation-free-zone} already illustrated how this constitutive depth manifests within the sensory-operational sphere: discrete droplets as hyletic givenness, their perceptual organization into tracklike configurations as passive synthesis, the experimentalist's identification of a decaying kaon as active constitution, and the community-sustained calibration norms as intersubjective sedimentation.\footnote{There is no reason in principle why the same constitutive layering should not be operative in the conceptual and mathematical spheres as well: mathematical structures, for instance, are not simply given as formal objects but are encountered through sedimented notational and calculational habits, actively constructed through proof and derivation, and sustained as shared frameworks through the intersubjective practices of a mathematical community. We return to this point in Section~\ref{sec:case-study}, where the case study on identical particles makes the cross-sphere application of the phenomenological vocabulary concrete.} The four layers thus instantiate the two axes introduced above: moving from hyletic givenness through passive synthesis to active constitution, the degree of givenness systematically decreases while the degree of conceptual load correspondingly increases. Intersubjective sedimentation marks a further dimension: it does not so much add conceptual load as entrench and distribute it, rendering the commitments operative at the level of active constitution invisible precisely by making them communally habitual. The phenomenological layering also makes precise why the sensory-operational sphere anchors regressive inquiry: it is the sphere in which givenness is highest and sedimented conceptual load is lowest, and it is therefore the level at which inquiry can begin with the fewest unexamined commitments already in place. Its deliverances function as \emph{incorrigible admittances} \cite{PantazakosWiltscheLifeworld2026}: not epistemically certain, but pragmatically indispensable in the sense that a practice in which they were denied wholesale could not sustain scientific disagreement at all. Two physicists may disagree fundamentally about what a flash in a cloud chamber signifies---whether it traces a particle trajectory, evidences a wavefunction collapse, or something else entirely---and that disagreement is itself a form of rational scientific exchange. Should they disagree about whether the flash occurred, that disagreement could be investigated too, but only by appeal to further registrations they do share. The flash is not indubitable; what is indispensable is not any particular registration but the availability of some shared ones---and, at the limit, of the shared world of the laboratory within which registrations are made at all.

This appeal to a minimally loaded stratum could seem to be at odds with one of the better-established results in the philosophy of observation. Since Hanson and Kuhn it has been a commonplace that there is no theory-neutral observation language, and that what an observer sees is conditioned by the framework within which they have been trained \cite{hansonPatternsDiscovery1958, kuhnStructureScientificRevolutions1970a}. We accept this without qualification. The analysis of the cloud chamber offered above is itself an analysis of theory-ladenness: its point was that what the trained experimentalist sees is already articulated in terms of theoretical entities, and that the distance between that and what is perceptually available measures how much interpretive work is accomplished without reflection. We do not claim that a stratum of pure and uninterpreted data can be reached; the qualifications entered above concerning hyletic givenness were meant to forestall exactly that reading.

What we reject is not the theory-ladenness thesis but the assumption that ladenness is an all-or-nothing affair. That assumption has not survived closer study of experimental practice. Karaca distinguishes strong from weak senses of theory-ladenness on the ground that the background theories, models, and phenomenological theories composing a theoretical framework stand in different relations to experimental data, so that experiments are laden to differing degrees \cite{karacaStrongWeakSenses2013}; exploratory experiments, conducted with merely phenomenological parameters, can yield results that do not depend on the theory they eventually support. Ackermann's observation about instruments points the same way: an instrument establishes an invariant relation between its operations and the world, so that after a change in theory the reading remains what it was, even though what we take it to tell us may not \cite{ackermannDataInstrumentsTheory1985}. Galison's history of the measurements of the gyromagnetic ratio---which span classical electromagnetism, the old quantum theory, and the new quantum mechanics---documents precisely this persistence of experimental results across conceptual change \cite{galisonHowExperimentsEnd1987}.

The privilege we claim for the sensory-operational sphere is accordingly not that of an epistemic foundation but a dialectical one. We do not claim that its deliverances are certain or immune from revision, nor that they are free of constitutive achievement, nor that they stand outside the conceptual resources of the community that registers them. We claim that they are what parties to a foundational disagreement can provisionally hold in common for the purposes of a given inquiry. Such common ground is selected rather than given, and its selection requires justification. For a reconstruction, three considerations guide it: the commitments must be shared by the parties to the question at hand; they must not include the structure the reconstruction is meant to derive, on pain of circularity; and among the commitments meeting these conditions, those carrying the least conceptual load are preferred. Mathematical and theoretical commitments may well be shared, but where they are, they typically either belong to what is to be derived or are among the sedimented commitments the analysis sets out to examine. The selection also remains open to scrutiny, as Collins's experimenters' regress makes clear: since a properly functioning apparatus is one that yields correct results, and a correct result is one produced by a properly functioning apparatus, no independent criterion is available to break the circle \cite{collinsChangingOrderReplication1992}. The case from which Collins developed the regress---the dispute over Weber's claimed detections of gravitational waves---was a disagreement about whether a signal had been registered at all, and it was conducted as scientific exchange. What was disputed, however, was not whether the detectors had produced output, but whether that output contained a signal---a claim of considerably higher conceptual load, contested by appeal to recordings, calibrations, and procedures of analysis that the parties continued to share. Claims that something has been registered are therefore not exempt from dispute; but such disputes are typically conducted at a higher level of conceptual load, by appeal to what is registered at a lower one. When such a claim becomes disputed, it leaves the common ground and becomes an object of investigation in its own right, and the inquiry must anchor itself in what the parties can still share. What the regress does not show is that a reconstruction can proceed without any provisionally shared base; and it is only such a base, selected for stated reasons and open to revision, that we claim.\footnote{For further details on how the phenomenological notion of constitution relates to scientific observation and the wider debate on theory-ladenness, see \cite{PantazakosWiltscheLifeworld2026}.}

To summarize: The phenomenological vocabulary is not an external imposition on the three-sphere analysis but the descriptive resource it requires: a means for carrying out the interpretation-free zone's demand for a systematic inventory of the full constitutive structure of quantum practice, without prematurely collapsing one level into another or privileging one sphere at the expense of the rest.

\subsection{From description to derivation}
\label{sec:practice-literature}

That practice is constitutive for scientific knowledge is, as argued earlier, no longer a contested claim. What has proved harder is to say what exactly follows from it. A descriptive inventory of a practice, no matter how detailed, does not by itself indicate what of its features bear on a foundational question and which are contingent; nor does it indicate when such an inventory is complete, relative to the task at hand. The gap is an instance of a more general one. The editors of one of the most comprehensive surveys of the field identify the question of how a practice-based account can be \emph{normative} rather than merely descriptive as among its main unresolved problems---one that arose as a reaction to the merely descriptive beginnings of the movement's early phase \cite[section V.3]{solerSciencePracticeTurn2014}. The same difficulty is visible in miniature in the epistemology of experiment, where the long dispute over whether experimental outcomes are accepted on normative-epistemological grounds or through contingent processes of communal stabilization has, according to both sides of the dispute, no evident route to resolution\cite{franklinNeglectExperiment1986, pickeringManglePracticeTime1995}.

The framework promoted here offers an answer for one domain, and it has two parts. The first is a criterion of \emph{relevance}. The two axes introduced in the preceding section do not only describe the strata of quantum practice; they \emph{order} them. Degree of givenness and degree of conceptual load jointly guide where an inquiry that seeks to minimize unexamined commitment should begin, and what counts against a stratum serving as its starting point. This is \emph{the} substantive contribution of phenomenology, and it is not a matter of vocabulary: the ordering is principled rather than just stipulated because it follows from an account of how the deliverances at each level are constituted, and it supplies the reasons on which the selection of a provisionally shared base, described in the preceding section, can be justified and contested.

The second is a criterion of \emph{closure}. A descriptive survey of practice has no natural stopping point; one can always attend to further detail, and nothing internal to the survey indicates when enough has been assembled. Reconstruction supplies a stopping condition, but a task-relative one. When a specified formal result can be derived from what the survey has surfaced---together with whatever parts of the existing formalism the derivation takes as given---the inventory is sufficient for that result. This is a condition of formal adequacy, and it should not be overstated. A successful derivation does not show that its premises are the only appropriate ones, that the practice it leaves aside is irrelevant, or that the interpretation it suggests is complete; different reconstructions may recover the same formalism from different premises, with different philosophical implications. Closure in this sense ends the survey for a given formal task; it does not close the wider philosophical inquiry, which requires justification of its own. Even so, the condition does work that a descriptive survey cannot do by itself: without a derivation to complete, the appeal to practice remains open-ended in precisely the way that has limited its foundational purchase elsewhere.

It might be objected that this reintroduces the problem diagnosed in Section~\ref{sec:interpretation-game}: if neither the shared base nor the premises of a derivation are uniquely fixed, some selection is unavoidable, and selection was the mark of normative preselection. Some selection is indeed unavoidable; no inquiry begins from nowhere. What distinguishes the selection described here from normative preselection is not its absence but its status. Normative preselection operates before the analysis and out of view: explanatory ideals decide what counts as central or problematic without being stated as choices. The selection a reconstruction requires is made explicit in its premises, justified by stated reasons, and open to challenge on those reasons. Where different reconstructions recover the same formalism from different premises, the disagreement between them therefore concerns premises that can be compared, rather than questions the parties have, without noticing, posed differently.

\subsection{Cross-sphere tensions}
\label{sec:cross-sphere-tensions}

The three-sphere structure not only provides an illuminating descriptive inventory, it also provides a diagnostic framework for locating the characteristic conceptual difficulties of quantum theory.  By taking the full practice of quantum theory---rather than any isolated fragment of its formalism---as the unit of analysis, and by articulating that practice in terms of the three spheres identified above, we are in a position to ask where the practice strains against itself.  What we propose, and illustrate in what follows, is that several of the deepest difficulties of quantum theory are best understood as \emph{cross-sphere tensions}: points at which commitments operative in one sphere fail to cohere with what is delivered by another. From this perspective, the familiar paradoxes of quantum theory---such as the measurement problem---are not free-floating puzzles awaiting resolution by interpretive ingenuity. They are symptoms of something more systematic: a structured mismatch between spheres. What distinguishes such a mismatch from an interpretive puzzle redescribed in a new vocabulary is a criterion with two conditions. A difficulty counts as a cross-sphere tension when it can be specified as a mismatch between a commitment locatable in one sphere and a deliverance locatable in another, and when the question of which of them to revise cannot be settled from within either sphere alone. The resolution itself may well be confined to a single sphere---abandoning an explanatory ideal is a revision of the conceptual sphere only. What the criterion requires is that the reasons for preferring one revision over its alternatives be drawn from more than one sphere. A difficulty that can be both specified and settled within a single sphere---an inconsistency internal to a formal system, say, or a conceptual unclarity that yields to analysis alone---is not a cross-sphere tension, whatever vocabulary is used to describe it. A difficulty that meets the criterion is one whose sources and candidate remedies are distributed across spheres, which is a substantive finding about where it must be examined rather than a restatement of the difficulty itself.

The criterion earns its keep by what it delivers. Applied to the case of identical particles in Section~\ref{sec:identical-tensions}, it does not merely relabel the question of particle individuality. It identifies where the conceptual sphere's commitment to unconditional persistence loses its operational underwriting---in the paradigm case analysed there, within the collisional region of a scattering experiment, and more generally wherever individual tracking is unavailable, as it is also for particles in bound or condensed states. And it identifies where the reasons for revising that commitment come from: the revision takes place in the conceptual sphere, but what motivates it is what the sensory-operational sphere can and cannot underwrite and what the mathematical sphere requires in the form of the symmetrization postulate. A diagnosis that yields both a location and a source of reasons of this kind is doing work that a redescription cannot.

As we have emphasized earlier, classical mechanics owes its status as a benchmark not only to its empirical predictive power but to the coherence of its practice: the mutual reinforcement among its three spheres that the previous section described. Its conceptual commitments, its mathematical structures, and its sensory-operational procedures were constitutively interlocked rather than independently developed and subsequently reconciled. The deterministic equations of motion did not merely coexist with the classical ontology of persisting, re-identifiable objects---they expressed it. And the experimental procedures for measuring position and momentum presupposed that ontology rather than straining against it. This is what made it possible---at least in retrospect---to treat classical mechanics as furnishing a unified conception of physical reality, rather than merely a predictive apparatus.

In quantum theory, this alignment breaks down at multiple points, and it is worth distinguishing two sources of pressure. The first is external: conceptual commitments formed within the classical framework are imported into a quantum context where they cannot be straightforwardly integrated. The commitment to determinism is a clear example. It is a high-level explanatory ideal inherited from classical physics, and the probabilistic form of the Born rule does not by itself support it. Nor, however, does the Born rule exclude it: deterministic underlying dynamics can reproduce quantum statistics, as Bohmian analyses of quantum equilibrium have shown \cite{durrQuantumEquilibriumOrigin1992, durrQuantumEquilibriumRole2004}. It is precisely this that makes the case a cross-sphere tension in the sense defined above. The ideal can be retained by enriching the mathematical sphere with additional structure, or abandoned through a revision of the conceptual sphere alone; and which course to take cannot be settled by examining either the ideal or the formalism in isolation. Similarly, the assumption that measurement passively reveals pre-existing properties---a conceptual commitment integral to the classical understanding of observation---conflicts both with the mathematical fact that measurement generically updates the quantum state and with the sensory-operational reality that experimental interventions are constitutive of the outcomes they produce.

The second source of pressure is internal, and subtler. It does not arise from the deliberate imposition of classical ideals but from what happens when one attempts to make sense of a selected part of the quantum formalism on its own terms. As we shall see in more detail, the identical particle case is exemplary: there may be no obvious intent to impose classical metaphysics, and yet, in the very attempt to interpret the symmetrization postulate, notions alien to quantum theory---persistence and reidentifiability---slip into the analysis through the natural-language vocabulary and the standard reading of the notation. The pressure here is not top-down but internal to the interpretive process itself, generated by conceptual residues carried by that reading before interpretation begins.

What the three-sphere analysis reveals is that these tensions are not isolated puzzles to be resolved one by one, but symptoms of a systematic misalignment between the conceptual sphere---still largely shaped by classical explanatory ideals---and what the mathematical and sensory-operational spheres actually require. The interpretation game, by taking the textbook formalism as its fixed starting point and projecting a framework of conceptual expectations onto selected parts of it, offers no systematic occasion to ask whether those expectations were warranted before the analysis began. The regressive-phenomenological approach instead begins from a careful, phenomenologically disciplined analysis of the practice as a whole---and proceeds by identifying where, precisely, the spheres come apart. The cross-sphere tensions are not obstacles to be explained away but diagnostic findings: their identification is a first step toward a methodologically transparent engagement with the interpretive challenge of quantum theory. Once identified, they call for more than repair within whichever sphere happens to be in view. They call for an examination of the reasons each sphere supplies for one revision over another---and reconstruction, by re-deriving the formalism from operational foundations, is a way of making those reasons explicit. The case study that follows illustrates this diagnostic function in detail, taking the identical-particle formalism as its focus.

\section{Case study: identical particles}
\label{sec:case-study}

The diagnostic framework developed in the preceding section can now be put to work. Our approach takes the full practice of quantum theory as its unit of analysis. The case of identical particles fits this bill directly: the questions it raises---about persistence and the conditions of reidentification---cannot be posed, let alone answered, without attending to how all three spheres of quantum practice bear on them and interact.\footnote{The following discussion is a phenomenological analysis of the reconstruction-based interpretation of the identical-particle formalism presented in~\cite{Goyal2025b}.  The present discussion places the interpretation within the conceptual framework developed herein.}

\subsection{The interpretation game and identical particles}
\label{sec:identical-interpretation-game}

The standard approach to identical particles in quantum foundations proceeds by direct philosophical reflection on the formalisms---principally the Dirac--von Neumann formalism for identical particle systems, and the Fock formalism---that are standardly employed to describe such systems.  These formalisms have as their common source the symmetrization postulate, \emph{viz.} the formal constraint that the state of a system of identical particles must be either symmetric or antisymmetric under permutation of the indices:~for two particles, $\psi(x_1, x_2) = \pm\psi(x_2, x_1)$, where the sign is chosen according to whether the system is bosonic or fermionic.  From this formal fact, interpreters have drawn two quite different metaphysical conclusions. Dirac, taking the state formalism that he developed at face value, concluded that although identical particles are individuals, they are \emph{absolutely indistinguishable}, i.e. that they are persistent but not reidentifiable\footnote{To be precise, Dirac states ``If a system in atomic physics contains a number of particles of the same kind, \emph{e.g.} a number of electrons, the particles are absolutely indistinguishable one from another. No observable change is made when two of them are interchanged.''~\cite[\S62]{Dirac1930}.  His implicit assertion that two particles can be \emph{interchanged} implies their persistence; otherwise, interchange would be physically meaningless.  The claim that such interchange generates `no observable change' implies the impossibility of reidentification by any observer.}---a strong metaphysical claim about their nature.  On the basis of index-free accounts of the quantum statistics reflected in the first derivations~\cite{Bose1924, Fermi1926} of Bose-Einstein and Fermi-Dirac statistics, and the later Fock space formalism~\cite{Fock1932}, Schr\"odinger~\cite{Schroedinger1952} drew a stronger conclusion, \emph{viz.}  that identical particles lack absolute transtemporal identity, and thus cannot be regarded as individuals in the classical sense.\footnote{Schr\"odinger states:~``If I observe a particle here and now, and observe a similar one a moment later at a place very near the former place, not only cannot I be sure whether it is `the same', but this statement has no absolute meaning.''~\cite[p.~131]{Schroedinger1952}.  He elaborates:~``[...] it is better to regard a particle not as a permanent entity but as an instantaneous event.   Sometimes these events form chains that give the illusion of permanent beings---but only in particular circumstances and only for an extremely short period of time in every single case.''~\cite[p.~132]{Schroedinger1952}.   Although Schroedinger recognizes that a `restricted notion of identity' is needed to make sense of particle tracks~\cite[p.~114-115]{Schroedinger1950}, his metaphysical view nevertheless appears to be that identical particles have no genuine transtemporal identity.}  These two positions, articulated almost a century ago, remain the principal options\footnote{In recent years, a few authors~\cite{Bigaj2020b,Bigaj2022,DieksLubberdink2020} have proposed an intermediate position, based in part on a reexamination~\cite{DieksLubberdink2011,Caulton2014} of the hitherto near-universal assumption that the indices in symmetrized states are particle labels.  For example, Bigaj proposes a notion of weak transtemporal identity~\cite[\S5]{Bigaj2020b} or partial genidentity~\cite[Ch.~6]{Bigaj2022}.  See~\cite{Goyal2025b} for further discussion.} in the contemporary literature~\cite{French2000}.

What is methodologically instructive about this situation is not the persistence of the disagreement---though that is notable as well---but the character of what drives it. Both positions are arrived at by a common procedure: take some mathematical formalism~(be it the symmetrization postulate, or the Fock space formalism) as the datum, and ask what it entails for the metaphysics of particle identity. The question is posed entirely within the mathematical sphere. Neither the sensory-operational conditions under which identical particles are actually detected and tracked, nor the heuristics employed during model construction, nor the conceptual commitments that are already operative in the language of "particle," "label," and "permutation" are brought under systematic examination before the interpretive work begins.

To see this more clearly, consider the language of the formalism itself. A system of two identical particles is represented by a state in a tensor product Hilbert space $\mathcal{H} \otimes \mathcal{H}$, with indices that label the two factors. These indices are standardly read as referring to two distinct particle-slots---a reading that imports the assumption that there are two numerically distinct entities to be labelled. The symmetrization postulate then restricts which states in this space are physically admissible, but on this reading it does so within an architecture already taken to represent distinct individuals. The conceptual commitment to individuality is thus not introduced at the interpretive stage; it arrives with the standard reading of the formalism, carried there by the vocabulary through which the formalism was built and is taught. When the interpreter asks what the symmetrization postulate entails for particle individuality, the answer is shaped by a question that inspection of the formalism does not itself raise: whether the commitment to individuality that structured its standard reading was warranted in the first place.

The same importation of implicit metaphysics through seemingly innocent vocabulary occurs in the natural-language component of the formalism. The word "particle" does not enter quantum theory as a defined theoretical term with a fixed operational meaning. It arrives trailing a dense network of conceptual associations inherited from classical mechanics and from everyday experience of medium-sized physical objects: the association of a particle with a persistent individual whose identity across time is a fact of the matter independent of any experimental procedure. These associations constitute what we may call the conceptual baggage---implicit metaphysics so deeply sedimented that it functions not as hypotheses but as the tacit grammar of the discourse. They govern what questions can be asked and what answers will count as intelligible, without ever being made explicit as assumptions subject to scrutiny.

The result is a form of normative preselection of a particularly instructive kind. Because the inquiry begins with the mathematical sphere---taking the symmetrization postulate as given and asking what it entails---the question of what implicit metaphysics the formalism's standard reading already carries does not arise as a question. The impasse between individuality and non-individuality is a predictable outcome:~both positions are generated by reflecting on a formalism whose classical conceptual inheritance has not been examined, and so both tend to affirm or negate classical individuality rather than asking whether that concept was the right starting point. The disagreement is real, but it is a disagreement within a shared conceptual frame that neither party has stepped outside of---and the methodology of the interpretation game does not itself prompt either party to step outside of it.

The impasse is not, therefore, a sign that the metaphysical question is intractable. It is a sign that the question has been posed at the wrong level---after the conceptual commitments that shape its meaning have already silently done their work.

\subsection{Applying the epoch\'e}
\label{sec:identical-epoche}

The epoch\'e, as introduced in Section~\ref{sec:epoche-interpretation-free-zone}, brackets the silent authority of sedimented theoretical commitments in order to make them visible as commitments rather than allowing them to govern inquiry from behind the scenes. Applied to the case of identical particles, it yields a sequence of disclosures that run through all three spheres.

Begin at the sensory-operational level. The paradigm experimental context for systems of identical particles is a detection experiment: electrons, photons, or other particles are prepared, allowed to interact or evolve, and registered at detectors. What the detectors record are events---localized detection outcomes, spatially and temporally stamped. Performing the epoch\'e here means to resist the immediate identification of each detection event with a persistent particle individual. In the natural attitude of the trained experimentalist, a pair of detection events at positions $\ell_1, \ell_2$ at $t_1$ is already seen as two particles; the term "particle" carries with it the assumptions of persistence and the possibility of reidentification. Bracketing these assumptions does not eliminate the detection events---they remain, in the sense established earlier, as incorrigible admittances: the pragmatically indispensable base that anchors the experimental situation independently of any theoretical identification. What is given at this level is simply a pair of localized detection outcomes. Anything further one could say about the physical situation is a matter of additional constitutive layers.

Moving to the mathematical sphere, the epoch\'e reveals an analogous sedimentation---and one that runs deeper than it might initially appear. The key observation is this: the commitment to individual persistence does not enter quantum theory at the interpretive stage, when the philosopher or philosophically inclined physicist reflects on the completed formalism. It enters much earlier, at the modelling stage, when raw experimental data is first connected to formal description. In the standard experimental analysis of a bubble chamber image, for instance, each curved track-segment is associated with a ``particle'' understood as a persistent individual---an entity that can be tracked, reidentified, and assigned a definite transition from one location to another. This association is not a theoretical conclusion but a pre-theoretical move, one that is so habitual that it is rarely noticed. This translation from data to formal description is then effected through the introduction of particle indices: by assigning index 1 to one track-segment and index 2 to another, the pre-theoretical commitment to two distinct persistent individuals is encoded into the way the tensor product space $\mathcal{H} \otimes \mathcal{H}$ is read. On this standard physical reading, the indices do not merely label formal degrees of freedom; they are taken to refer to two numerically distinct persistent individuals. Their mathematical use does not itself require this reading, and it has been contested: it has been argued that the indices of symmetrized states need not be read as particle labels at all \cite{DieksLubberdink2011, Caulton2014}. What matters for the present analysis is that this is the reading the modelling heuristics supply by default, and the one the standard interpretive debate inherits. On that reading, the symmetrization postulate enters as a constraint on a structure taken to represent individuals from the outset---which is why, within that debate, it has seemed able to restrict individuality but not to dissolve it. To bracket this commitment, as the epoch\'e requires, is therefore not to bracket some feature of the finished formalism but to surface an assumption that was operative long before the formalism was written down, in the very first move that connects experimental outcomes to formal representation.

At the level of the conceptual sphere, the epoch\'e reveals what is perhaps the deepest source of the interpretive difficulty. 
The very phrase ``identical particles'' combines two commitments that should be kept apart. ``Identical'' has a precise and modest meaning:~the particles share all their state-independent properties, such as mass and charge. The weightier commitment is carried by ``particle'', together with the labels attached to it: that there are individuals, and that each persists---that what is registered at $t_1$ and what is registered at $t_2$ are stages of one and the same entity. It is this diachronic sense of identity, not the qualitative sameness expressed by ``identical'', that structures the question of individuality.  In the classical setting, the assumption of persistence is operationally underwritten at every moment: tracking procedures are in principle always available to confirm the continued individual existence of any particle. The assumption therefore never presents itself as an assumption---it is continuously confirmed by what the sensory-operational sphere delivers, and so sediments into an invisible default. What quantum mechanics removes is precisely this operational underwriting, but the conceptual sphere retains the orientation it developed under classical conditions, now sustained by habit rather than by support. What the epoch\'e makes visible is that the question driving the interpretation game---are identical particles individuals?---was already structured by this inherited and now unsupported default before any formal analysis began. And since the standard reading of the formalism inherited the same default, inspecting the formalism under that reading cannot settle the question: the reading and the question it is meant to answer share the same unexamined presupposition.

\subsection{Cross-sphere tensions and their reconstructive treatment}
\label{sec:identical-tensions}

The epoch\'e thus surfaces a specific pattern of cross-sphere tension in the case of identical particles. In the conceptual sphere, the background conviction of unconditional individual persistence is operative: it is assumed, as a matter of course, that each particle in a many-particle system continues to exist as a distinct individual throughout its history, and that its identity across time is secured independently of any experimental procedure for reidentifying it. In the sensory-operational sphere, however, this conviction loses empirical grounding at the precise points where it matters most. Consider two electrons entering a collisional region. Prior to the collision, each can, in principle, be tracked---coarse position measurements can establish which is which, consistent with the active character of quantum measurement at a resolution that does not disrupt the relevant dynamics. But within the collisional region, this tracking is no longer available: the active character of quantum measurement means that any attempt to monitor the particles with sufficient resolution to reidentify them individually would interfere with the very interaction under study. There is no experimental procedure, even in principle, that can confirm the individual persistence of each electron through the collisional region. The metaphysical assumption that they nonetheless continue to exist as distinct individuals has, at this point, lost what we may call its \emph{empirical cover}---the backing of a performable experimental procedure that would, if executed, confirm it.

This is not a merely practical limitation. It is a structural feature of the sensory-operational sphere: quantum measurement is active, and the active character of measurement sets principled limits on what can be operationally underwritten. The cross-sphere tension is, accordingly, not between one interpretation and another, but between the conceptual sphere's default commitment to unconditional persistence and the sensory-operational sphere's capacity to support it. Three claims need to be kept apart here. The first is that persistence cannot be operationally confirmed through the collisional region. The second is that the assertion that the particles persisted through that region---and hence that one particular transition occurred---should therefore not be admitted among the premises of a reconstruction. The third would be that persistence is incompatible with symmetrization and the interference it produces. The first is a finding about the sensory-operational sphere; the second is a methodological consequence drawn from it, in line with the criteria for selecting a shared base set out in Section~\ref{sec:structure-quantum-practice}: an assertion that lacks operational underwriting at the point where it would do its work is not admitted as a premise. This does not mean that persistence plays no role in the derivation: as we shall see, amplitudes computed on the assumption of persistence enter it; what is withheld is the assertion that any one of the transitions they describe actually took place. Neither of the first two claims establishes the third, and we do not claim it. The mathematical sphere registers the tension in a weaker way. The symmetrization postulate can be squared with a reading on which the labels refer to persisting individuals, but only at the price Dirac paid: individuals that are in principle not reidentifiable (Section~\ref{sec:identical-interpretation-game}). That this price is not visible as a price to an approach that begins by taking the formalism as given is the point at issue: on the standard reading of the notation, the commitment is in place before the calculation begins.

The reconstructive step consists in addressing these tensions directly rather than inheriting them. One of us has developed a reconstruction of the identical-particle formalism that confines itself to what the experimental set-up warrants~\cite{Goyal2015}. Its premises and scope can be stated briefly. Consider detections at locations $\ell_1, \ell_2$ at time $t_1$, followed by detections at $m_1, m_2$ at $t_2$. If two persistent particles were responsible, one of two transitions would have occurred unseen---the direct ($\ell_1 \to m_1$, $\ell_2 \to m_2$) or the indirect ($\ell_1 \to m_2$, $\ell_2 \to m_1$)---with Feynman amplitudes $\alpha_{12}$ and $\alpha_{21}$ computable by standard methods. The reconstruction brackets the assertion that either transition occurred, and so does not combine these amplitudes by the Feynman sum rule. In its place it adopts the \emph{operational indistinguishability postulate} (OIP): the overall amplitude is some function $\alpha = H(\alpha_{12}, \alpha_{21})$, to be determined, together with an analogous assumption for detections at three times. A second premise, the \emph{isolation condition}, is drawn from established modelling practice: for identical particles in mutually isolated subsystems, such as electrons in separate hydrogen atoms, identicality is found to be irrelevant, so that $|H(\alpha_{12}, 0)| = |\alpha_{12}|$ and $|H(0, \alpha_{21})| = |\alpha_{21}|$. Combined with Feynman's formalism for single systems, which the derivation takes as given, and with combinatorial symmetry requirements, these premises yield $\alpha = \alpha_{12} \pm \alpha_{21}$, which generalizes to $N$ particles and from which the state form of the symmetrization postulate follows. The scope of the result is accordingly specific: it recovers the symmetrization postulate from operational and practice-based premises within the existing quantum framework for single systems, not the quantum formalism as a whole.

From the perspective developed in this paper, the bracketing at the heart of this derivation is what the epoch\'e calls for: having surfaced the unsupported persistence assumption operative in the conceptual sphere, the reconstruction withholds the assertion it would license, while still making use of what can be computed on its basis. The derivation is then in a position to address a question that the standard interpretation game does not pose: why does the symmetrization postulate take the form it does, rather than some other mathematically possible form? The answer it provides is not an appeal to empirical success after the fact, but a derivation of the postulate from stated premises, each with an operational or practice-based motivation. The phenomenological framework does not add this result---it makes explicit the diagnostic logic that the reconstructive move already enacts.

\subsection{The result: potential parts and the individuality impasse}
\label{sec:identical-potential-parts}

The interpretive payoff of this reconstructive work is not merely negative---the removal of an unwarranted presupposition---but substantive. Once the reconstruction is in hand, the question of the metaphysics of identical particles can be posed in a form that is responsive to what all three spheres deliver. Two things need to be distinguished at this point. The formal result is the derivation just described. The concept of identical particles as \emph{potential parts} is a further, interpretive step: a metaphysical conception proposed in the light of that result, which the result makes available and motivates but does not by itself select over other conceptions compatible with it. What distinguishes the conception is where it begins: it does not presuppose numerical individuality and then ask whether it is preserved or violated, but begins from the operational situation and asks what metaphysical picture is consistent with it.

The key move is to treat persistence and nonpersistence not as mutually exclusive metaphysical theses---between which the formalism must adjudicate---but as complementary object-models, each of which captures something that the operational situation warrants and neither of which is adequate alone~\cite{Goyal2019a}. When two identical particles can be tracked through a given experimental context---when reidentification is operationally available---the persistence model applies: the particles can legitimately be treated as distinct individuals for the purposes of that context. When tracking is unavailable, and individual persistence lacks empirical cover, the nonpersistence model comes into play: the system is better described as a holistic object that gives rise to multiple detection outcomes without those outcomes being attributable to distinct persisting individuals. On this complementarity interpretation, the OIP is read as a mathematical synthesis of the two models, and the symmetrization postulate that follows from it appears not as a brute mathematical constraint but as the formal expression of a physically intelligible situation in which the classical concept of individual persistence does not apply unconditionally.

In~\cite{Goyal2025b}, these complementarity object-models are fused into the novel metaphysical conception that identical particles are appropriately viewed as \emph{potential parts} of a whole.  It is important to emphasize that the concept of potential parts represents a distinct methodological moment in its own right:~the return to the conceptual sphere after the regressive-analytic work has been completed. The epoch\'e cleared the ground by making sedimented commitments visible; reconstruction responded by deriving the formalism from an operationally disciplined base; and the concept of potential parts is what emerges when the results of that work are gathered back into the conceptual sphere and given articulate form. This is the final step of the regressive arc: not a free-standing metaphysical proposal, but a conceptual proposal that is answerable to what the preceding analysis has brought to light. The metaphysics it embodies is accordingly of a specific and constrained kind. It is not metaphysics in the sense of a doctrine about the deep structure of reality considered independently of any context of inquiry---a view from nowhere that purports to tell us what particles ultimately are. It is instead a \emph{localized} metaphysics: one whose scope is delimited by the practice from which it was excavated, and whose credentials derive from the constitutive structures that practice makes available. Potential parts are not posited on the basis of armchair reflection or imposed by theoretical preference; they are proposed in response to what the sensory-operational, mathematical, and conceptual spheres jointly deliver once the presuppositions that shaped the prior analysis have been bracketed, and they remain answerable to it. In this sense, the concept does not purport to describe reality from outside the practice; it offers an articulation of what the practice can be taken to track---one that, like any interpretation, must be weighed against others compatible with the same result.

This result bears on more than the interpretive impasse between individuality and non-individuality. It illustrates what the reconstructive-phenomenological approach makes possible in a case where it can be carried through: a metaphysics that is not imported from outside and imposed on the formalism, but one that is answerable to what the full practice of quantum theory delivers. The impasse proved durable, we suggest, not because the metaphysical question is unanswerable, but because it was posed in terms that carried forward the classical conceptual commitments responsible for the difficulty. Beginning from the formalism under its standard reading, with its vocabulary of labels and individuals, the debate tended to produce positions that either retained those commitments (individuality without reidentifiability) or negated them (non-individuality). The approach developed here dissolves this binary not by taking a position within it but by making visible the conditions under which it was generated.

It is not alone in moving beyond the binary. The intermediate positions noted in Section~\ref{sec:identical-interpretation-game}---weak or partial transtemporal identity, and readings on which the indices of symmetrized states are not particle labels---likewise reject the assumption that the choice lies between unconditional individuality and its outright denial, and they share our doubts about the particle-label reading of the indices. What the present approach adds is threefold. First, it traces that rejection to a specific operational finding: the loss of empirical cover for individual persistence where tracking is unavailable. Second, it supplies a criterion for when individuality does apply, namely where reidentification is operationally available, as for particles in mutually isolated subsystems. Third, the reconstruction yields an explicit alternative reading of the indices: in the derived state, they refer to detections rather than to particles. A fuller comparison is given in~\cite{Goyal2025b}. These are claims about the added value of the approach, not about its uniqueness: whether potential parts or one of the intermediate positions gives the better account of identical particles is a question the present analysis informs but does not settle.

\section{Conclusion}

The framework developed in this paper is not intended as an external philosophical commentary on a self-sufficient scientific program. Reconstruction is already a disciplined and methodologically rigorous undertaking; what the phenomenological framing adds is an explicit account of what the broader project is doing and why---why reconstruction-based interpretation, taking existing reconstructions as a stepping stone toward a conceptually nuanced understanding of quantum theory, offers an alternative to the methodology that underpins the interpretation game. The case study shows what this amounts to concretely. The analysis located where an unwarranted commitment enters---in the modelling heuristics and the standard reading of the indices---rather than merely asserting that one does; it made explicit, through the criteria of relevance and closure, why the reconstruction's premises were selected and what its derivation does and does not establish; and it kept apart three things that interpretive discussion tends to run together: the operational finding, the formal result, and the metaphysical conception built upon them. These are the concrete methodological benefits we claim. We do not claim that phenomenology is the only route to them, nor that it determines the metaphysical outcome; what it provides is a method by which they can be obtained systematically and stated explicitly. This is not post-hoc endorsement but the articulation of a methodological rationale that was implicit in the reconstructive strategy and that becomes actionable once it is made explicit. And it is worth noting that such articulation is not confined to retrospective clarification. The diagnostic tools developed here---the three-sphere analysis, the epoch\'e as a concrete analytical procedure, and the concept of cross-sphere tension as a diagnostic finding---could in principle be deployed during the active construction of a new theoretical framework, before a formalism has stabilized and before unexamined conceptual commitments have had the opportunity to sediment into it. Used in this way, the framework would function not as a diagnosis after the fact but as a resource for keeping an emerging practice honest with respect to its own operational and experiential conditions from the outset.\footnote{The "forgetting" at issue here has a precise theoretical context in Husserl's later work. In the \textit{Crisis}, Husserl argues that the progressive mathematization of nature initiated by Galileo produces a characteristic sedimentation of meaning: the operational and experiential conditions under which formal structures were originally constituted become invisible as those structures are handed down, institutionalized, and taken as self-subsistent. The result is what Husserl calls \textit{objectivism}---the illusion that the mathematized picture of nature simply \textit{is} nature, rather than a theoretical achievement built on a concealed experiential foundation \cite[Sec. 9]{husserlCrisisEuropeanSciences1970a}. The diagnostic and prophylactic function of the framework developed in this paper can accordingly be understood as a concrete methodological response to the sedimentation Husserl diagnoses at the level of scientific culture as a whole. For a sustained engagement with the broader consequences of this forgetting for contemporary scientific practice---including its tendency to generate systematic blind spots with epistemological and cultural ramifications---see \cite{frankBlindSpotWhy2024}.}

The case study of identical particles was chosen because it illustrates the framework at work on a concrete and long-standing problem. Whether the same approach proves fruitful elsewhere is a question this paper does not settle. It is worth saying, though, where we would expect it to apply: quantum field theory presents a configuration of the kind the framework is designed for, in which formal structure, renormalization heuristics, and the operational conditions of scattering experiments stand in a relation that has proved difficult to articulate. Whether the analysis extends further---to the interpretation of spacetime structure, or beyond physics to the history of mathematical practice, where the reception of newly introduced objects exhibits a comparable pattern---we leave open.

\section*{Acknowledgements}
% TODO: insert acknowledgements and funding information, identical to the
% journal version.
[To be completed.]
\nocite{Bopp2020,Fock2004}
\bibliographystyle{unsrt}  % numeric, in order of citation; RS.bst also works if you keep it alongside
\bibliography{References_Harald,references_master}

\end{document}